\documentclass[a4paper,10pt,journal]{IEEEtran}  
\IEEEoverridecommandlockouts     

\usepackage{algorithm,algorithmic}
\usepackage{graphicx}
\usepackage{textcomp}
\usepackage{xcolor}
\usepackage{graphics} 
\usepackage[outdir=./]{epstopdf}

\usepackage{pgfplots}
\pgfplotsset{compat=newest}
 \usetikzlibrary{plotmarks}
 \usetikzlibrary{arrows.meta}
 \usepgfplotslibrary{patchplots}
 \usepackage{grffile}
\usepackage{tikz}
\usetikzlibrary{shapes, fit, decorations.markings, matrix, plotmarks, positioning, fit, spy, patterns, shadows, calc, backgrounds, arrows.meta,spy}
\usepackage[american]{circuitikz} 
\definecolor{mustard}{RGB}{7,194,201} 
\tikzstyle{place}=[circle,draw=black!50,fill=mustard, thick,  inner sep=0pt,minimum size=8mm]
\tikzstyle{connection}=[circle,fill=black,inner sep=1.5pt]
\usepackage{mathrsfs}
\definecolor{mycolor1}{rgb}{0.00000,0.44700,0.74100}%
\definecolor{mycolor2}{rgb}{0.85000,0.32500,0.09800}%
\definecolor{mycolor3}{rgb}{0.92900,0.69400,0.12500}%
\definecolor{mycolor4}{rgb}{0.49400,0.18400,0.55600}%
\definecolor{mycolor5}{rgb}{0.46600,0.67400,0.18800}%

\definecolor{node_colour}{HTML}{009999}

\tikzstyle{place}=[circle,draw=black!50,fill=node_colour, thick,  inner sep=0pt,minimum size=8mm]
\tikzstyle{connection}=[circle,fill=black,inner sep=1.5pt]
\tikzstyle{vertex1}=[scale=1,draw,circle,fill=node_colour]
\tikzstyle{edge} = [draw,-]

\usepackage[font=footnotesize,caption=false]{subfig}
\usepgfplotslibrary{fillbetween}

\usepackage{mathtools} 
\usepackage{amsmath,amssymb,amsfonts}
\usepackage{amsthm}
\usepackage{mathdots}
\usepackage{commath}
\usepackage{bbm}
\usepackage{dsfont}
\usepackage{booktabs}

\def\BibTeX{{\rm B\kern-.05em{\sc i\kern-.025em b}\kern-.08em
    T\kern-.1667em\lower.7ex\hbox{E}\kern-.125emX}}
    
\newtheorem{theorem}{Theorem}
\newtheorem{corollary}{Corollary}
\newtheorem{lemma}{Lemma}
\newtheorem{proposition}{Proposition}
\newtheorem{assumption}{Assumption}
\newtheorem{case}{Case}

\theoremstyle{definition} 
\newtheorem{definition}{Definition}

\usepackage{caption}
\theoremstyle{remark}
\newtheorem{remark}{Remark}

\DeclareCaptionLabelFormat{algnonumber}{Algorithm}
\newcommand{\ts}[1]{{\textnormal{#1}}}

\newcommand{\ie}{\emph{i.e.}\ }
\newcommand{\ith}{$i^{\ts{th}} \ $}
\newcommand{\jth}{$j^{\ts{th}} \ $}
\newcommand{\eg}{\emph{e.g.}\ }

\newcommand{\mc}{\mathcal}

\newcommand{\mbb}{\mathbb}

\newcommand\st{\colon~}

\newcommand{\myreferences}{library}

\title{Nonsmooth Decentralized Voltage Controller for Constrained Regulation of DC Microgrids with Constant Power Loads}
\author{Grigoris Michos, Apostolos S. Manasis, George C. Konstantopoulos
\thanks{This work was performed within the TARGET-X framework, a project funded by the Smart Networks and Services Joint Undertaking (SNS JU) under Horizon Europe (funding number 101096614). The authors are with the
Department of Electrical and Computer Engineering, University of Patras, Rion 26504, Greece.
        {\tt\small (e-mail: \{grmichos,a.manasis\}@upatras.gr, \\ g.konstantopoulos@ece.upatras.gr)}. \\
© 2025 IEEE.  Personal use of this material is permitted.  Permission from IEEE must be obtained for all other uses, in any current or future media, including reprinting/republishing this material for advertising or promotional purposes, creating new collective works, for resale or redistribution to servers or lists, or reuse of any copyrighted component of this work in other works.}%
}

\begin{document}
\maketitle

\begin{abstract}
This paper presents a novel decentralized voltage controller that enforces state constrains at all times and significantly enhances the transient response of DC Microgrid networks with constant power loads. The structure of the proposed controller ensures the existence of a positive invariant set under the solution of the dynamics, enforcing boundedness of each nodal voltage around a rated value. A rigorous analysis is presented to formulate sufficient conditions on the controller tuning parameters such that the boundedness property is guaranteed despite the time-varying nature of the nonlinear load demand. Closed-loop stability of the entire DC Microgrid with respect to desired reference points is analytically proven by employing a suitable Lyapunov function. This allows us to estimate the region of attraction of the desired equilibrium and obtain conditions under which system stability is ensured at all times. Furthermore, the structure of the proposed controller significantly improves the convergence rate of the closed loop system when compared with similar approaches in the literature. The theoretic results are verified in both experimental and power hardware-in-the-loop testing scenarios, while demonstrating fast voltage restoration in cases of load demand fluctuations and constrained regulation to the desired voltage references.
\end{abstract}
\section{Literature Review}

The spark for an electrification revolution has encouraged the development of electric vehicles and a plethora of other application that are of DC nature, e.g. HVDC transmission networks, battery storage systems and fuels cells among others \cite{barnes2017hvdc,beheshtaein2019dc}. As a result, the concept of DC Microgrids has been gaining an increasing attention in the literature, due to displaying increased efficiency and reliability in many different applications \cite{xu2017novel}. The main regulation objective of DC Microgrid networks is to drive the voltage of every agent to desired equilibria, while ensuring closed loop system stability. Traditionally, this is achieved by voltage-current droop controllers that are able to guarantee power sharing by setting the droop coefficients sufficiently larger than the line admittance \cite{augustine2014adaptive}. A plethora of droop control variations have been proposed in the literature to address the voltage deviation from the rated value or provide ancillary services such as optimal power sharing or fault ride-through capabilities \cite{gao2019primary}. A nonlinear droop controller was proposed in \cite{cingoz2016plug} to minimize the operation cost in various grid topologies. A sliding mode control scheme was designed in \cite{martinez2019sliding} for a single boost converter connected to a constant power load (CPL) in order to analyse the stability properties of the system equilibria. However, the majority of studies either adopt a static system model or investigate simplified system topologies via linearization methods, which limits the range of possible applications. 

A major challenge in the regulation of Microgrids is realised when CPLs are present in the network, a type of load that displays incremental negative impedance characteristics that can lead to system instability \cite{su2016stability} and voltage collapse \cite{simpson2016voltage}. This load type arises naturally due to the fact that most loads that are connected to a DC distribution network are interfaced via power electronic converters, hence resulting in a constant power demand behaviour \cite{simpson2015resistive}. A significant number of studies has been dedicated in analysing the nonlinear behaviour of CPLs, in an effort to formulate sufficient conditions for closed loop system stability.  The existence of stable network equilibria in the presence of CPLs has been extensively studied, e.g \cite{wang2022toward,herrera2015stability} or \cite{xia2022existence}. While promising results have been shown, the stability analysis is limited to a linearization region around a desired operating point. Hence, one cannot analytically guarantee that the system remains stable in large fluctuations of the load demand. In an effort to characterize the region of attraction of stable equilibria, passivity approaches were investigated in \cite{ferguson2023increasing,malan2024passivity}. While sufficient stability guarantees can be derived, passivity approaches often require  the existence of strictly passive elements within the network. This is often translated in the requirement that the effect of the CPL demand is mitigated by the resistive component of the load; this conclusion was also highlighted in \cite{xing2025distributed}. Therefore, the question remains of how to ensure stability of the network in conditions with purely CPL demand.

Except from guaranteeing closed-loop system stability, a vital requirement is ensuring system operation within a predefined operating range. This is particularly important in the presence of CPLs that display high transients during perturbations of the load demand \cite{zhang2019statistical}. This behaviour can damage the electronic components of power converters surpassing their operating limitations and disturb the overall system performance. For this reason, enforcing constrained operation is necessary to ensure safe operation of the equipment. This problem has been investigated in hierarchical architectures, where a supervisory control layer enforces active power curtailment to mitigate voltage rises \cite{ferreira2012distributed}.  Optimal control has also been used in solving the optimal power flow problem and simultaneously ensuring saturation of voltage references in a desired set \cite{li2018optimal}. However, these approaches can only ensure boundedness of the steady state voltage, without providing any guarantees during transient performance. { The problem of enforcing constraint operation at all times is traditionally solved in the literature via optimization-based approaches, with Model Predictive Control (MPC) being one of the most popular \cite{kouvaritakis2016model}. These approaches have been proposed in supervisory controllers, see \cite{batiyah2020mpc,yang2021distributed}. However, considering that the low-level control of Microgrid networks has low inertia \cite{dorfler2023control} and operates in small time scales, the application of an optimization-based technique is difficult to implement in practice. The tasks of system discretization in sufficiently small intervals, online solution of optimization problem and application of the control law in a time-sensitive manner impose a large computational requirement, and would be practically infeasible, especially when considering the limitations of the available hardware.} Other approaches involve the use of saturation devices, however one needs to be concerned with the induced performance degradation and, in some cases, even instability, as reported in \cite{bottrell2013comparison,hippe2006windup}. The studies of \cite{moreno2017control,iovine2018bounded} investigate bounded controllers for DC microgrids but are restricted in enforcing constrains only on the system input.  In \cite{kosaraju2021safety}, the use of control barrier functions was investigated to ensure boundedness of the system states in predefined constraint sets. A similar approach was also presented in \cite{singh2022bounded}. However, in both cases, the authors study this problem in the presence of solely linear loads. Nonlinear loads have been considered in \cite{braitor2022stability}, a study that has also investigated meshed microgrid topologies. However, the stability of the system is investigated via a linearization approach without providing an estimation for the system's region of attraction. Local input-to-state stability for a power converter connected to a CPL was shown in \cite{papageorgiou2020voltage}, without investigating system boundedness or the extension to a network of power converters and loads.

It is evident that the regulation of DC microgrids with CPLs is a challenging task, which becomes even more difficult when additionally requiring state boundedness and system robustness with respect to load demand perturbations. However, ensuring the above is critical for the system reliable and safe operation. {To the authors' best knowledge, despite the importance of the topic, there is a lack of studies aiming to fulfil the aforementioned objectives, \ie enforcing constrained regulation of low-inertia Microgrid networks in the presence of CPLs. On the contrary, the literature review reveals that the focus is on bounding the network setpoints, which omits transient performance. While system transients may be trivially negligible in sufficiently damped systems, this is not the case when considering the low-inertia characteristics of converter-based networks, especially in addition to the destabilizing negative impedance characteristics of CPLs.} In previous works of the authors \cite{konstantopoulos2020state,michos2022distributed}, boundedness of the state trajectory has been achieved in a decentralized manner, at the expense of system performance and practical implementability. At the same time, the effect of the CPL on the characterization of the induced positive invariant set has not been yet extensively studied, while the stability of the closed loop system was limited to linearization approaches around a desired equilibrium point. This study significantly extends previous works; specifically the contributions of this work are:
\begin{itemize}

\item \textit{C1}: A decentralized voltage controller for DC microgrids with CPLs is proposed. We use geometric tools to prove the existence of a robustly positive invariant set for the state trajectory, and deduce sufficient conditions to ensure this property by considering bounded time-varying CPLs. Contrary to the literature \cite{aguilar2021pi,li2018optimal}, this behaviour is achieved by the induced dynamic properties of the controller, guaranteeing boundedness both during transient and steady state performance. Furthermore, as opposed to similar approaches investigating this problem, we consider pure CPL demand, \ie without a resistive components that can counteract the destabilizing effect of the CPL.

\item \textit{C2}: For the first time, we employ a suitable Lyapunov function to deduce sufficient conditions on the controller parameters, such that the closed loop system attains an asymptotically stable equilibrium point. We provide an estimate for the region of attraction and show that the system converges to a desired reference value.
{
\item \textit{C3}: Through application of a control-theoretic approach, we formulate analytic guidelines to tune the proposed controller parameters. This allows us to find the least conservative parameter values such that the desired closed-loop performance is guaranteed. We show that the complexity of the controller is low, since the tuning procedure does not require knowledge of the network parameters or topology. The reduction of complexity is also evident when compared to previous works of the authors that required solving an optimization problem online \cite{michos2022distributed} and other works in the literature that either require computation of derivatives in the control law, \textit{e.g.} \cite{cucuzzella2022voltage}  or sufficient network inertia to counteract the CPL effect \textit{e.g.} \cite{nahata2020passivity,de2018power}.
}
\item \textit{C4}: The proposed controller significantly improves the transient performance of previous approaches \cite{konstantopoulos2020state,michos2022distributed}, by adopting a non-smooth structure. We analytically prove that the closed-loop system adopts the desirable continuity properties, ensuring existence and uniqueness of the solution. Experimental and real-time power hardware-in-the-loop (PHIL) test scenarios demonstrate that this novel approach achieves faster convergence to desired references, while ensuring positive upper and lower bounds for the voltage trajectory. 

\end{itemize}

In what follows, Section II formally presents the investigated problem. Then, Sections III and IV introduce the proposed control scheme, provide results regarding the continuity, boundedness and stability of the closed loop system. Sections V and VI demonstrate the application of the proposed controller in different experimental and PHIL scenarios, while concluding remarks are provided in Section VIIs.

\subsection{Notation}
For a vector $a \in \mbb{R}^n$, the $s^{\ts{th}}$ self-Hadamard product is denoted by $a^s$, while $\norm{a}$ denotes the euclidean norm unless otherwise specified. The notation $[a]$ denotes a diagonal matrix with diagonal elements $[a]_{ii} = a_i$. The solution or ``flow" of a system of the form $\dot{x} = f(x)$ is denoted by the map $\phi(x_0,t)$ for initial state $x_0$ and some $t>0$. The saturation function is defined as $\ts{sat}(x,z,y)=x$, if $z \leq x \leq y$,  $\ts{sat}(x,y,z)=y$, if $x>y$, and $\ts{sat}(x,z,y)=z$, if $x < z$.

\begin{definition}[Robust Positive Invariant set]
Consider the dynamic system $\dot{x} = f(x,w)$ with  $x \in \mbb{R}^n$, under the effect of some unknown disturbance $w \in \mc{W} \subset \mbb{R}^n$. Let $\phi(t,x_0,w)$ denote the system trajectory map from some initial state $x_0$ and after a time $t>0$. A set $\mc{O} \coloneqq \left \{ x \in \mbb{R}^n \st \psi(x) = 0 \right\}$, where $\psi$ is a real-valued function, is called robustly positive invariant (RPI) set under the solution of the dynamics, if $x_0 \in \mc{O}$ implies $\phi(t,x_0,w) \in \mc{O}$, for any $w  \in \mc{W}$ and all $t>0$.
\end{definition}
\begin{theorem}[Bony-Brezis on Invariant sets \cite{redheffer1972theorems}]
Consider the dynamic system $\dot{x} = f(x)$, where $x \in \mbb{R}$ and a closed set $ \mc{O} \subset \mbb{R}^n$. Let $f$ and $\mc{O}$ satisfy the following two conditions:
\begin{itemize}
\item $\left| f(x)-f(y) \right| \leq K |x-y|$, for some constant $K>0$.
\item $\nu(y) \cdot f(y) \leq 0$, whenever $\nu(y)$ is normal to $\partial \mc{O}$ at $y$.
\end{itemize}
Then, $\mc{O}$ is positive invariant under the solution of the dynamics.
\end{theorem}
\section{Problem Formulation}
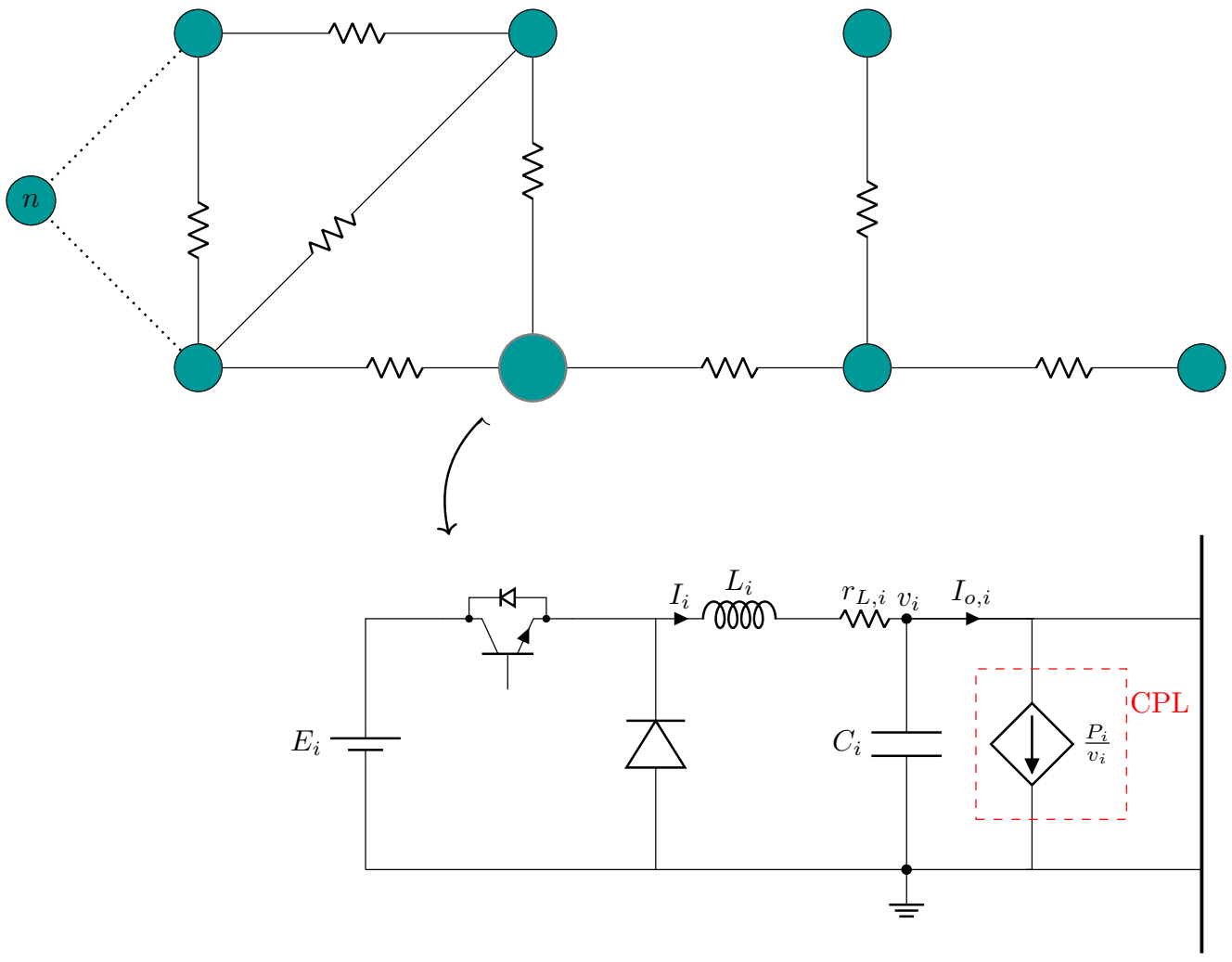
\begin{figure}[t]
	\centering
	\resizebox{1\columnwidth}{!}{%
		\begin{circuitikz}[american]
%
\node [vertex1] (Node1) at (-2,10) {\phantom{i}};
\node [vertex1] (Node2) at (2,6){$ i$};
\node [vertex1] (Node3) at (-2,6){\phantom{i}};
\node [vertex1] (Node4) at (2,10){\phantom{i}};
\node [vertex1] (Node5) at (-4,8) {$n$};
\node [vertex1] (Node6) at (6,6){\phantom{i}};
\node [vertex1] (Node7) at (10,6){\phantom{i}};
\node [vertex1] (Node8) at (6,10) {\phantom{i}};

\node (inv) at (1.7,1.5){};
\draw (Node1.east) to[/tikz/circuitikz/bipoles/length=8mm,R] (1.5,10) to[short] (Node4.west);
\draw (Node4.south) to[/tikz/circuitikz/bipoles/length=8mm,R] (2,7) to[short] (Node2.north);
\draw (Node2.west) to[/tikz/circuitikz/bipoles/length=8mm,R] (-1,6) to[short] (Node3.east);
\draw (Node3.north) to[/tikz/circuitikz/bipoles/length=8mm,R] (-2,9) to[short] (Node1.south);
\draw (Node3.north east) to[/tikz/circuitikz/bipoles/length=8mm,R] (1,9) to[short] (Node4.south west);
\draw (Node6.west) to[/tikz/circuitikz/bipoles/length=8mm,R] (3,6) to[short] (Node2.east);
\draw (Node7.west) to[/tikz/circuitikz/bipoles/length=8mm,R] (7,6) to[short] (Node6.east);
\draw (Node6.north) to[/tikz/circuitikz/bipoles/length=8mm,R] (6,9.5) to[short] (Node8.south);

\draw[dotted,thick] (Node1.south west) -- (Node5.north east);
\draw[dotted,thick] (Node3.north west) -- (Node5.south east);

\node [place] at (2,6){};
\draw[->] (1.4,5.4) edge[bend right,thick] (1,4);

\coordinate (VBottom) at (0,0);
%

\node[npn,bodydiode,rotate=90](S) at (1.7,3){};

\draw (VBottom) to[battery1,invert,l=$E_i$] ++ (0,3) -- (S.D);
\draw (S.E) --++(1,0) coordinate(a1);
\draw (a1) to [cute inductor,l=$L_i$,i>^=$I_{i}$] ++(2,0) to[/tikz/circuitikz/bipoles/length=7mm,R=$r_{L,i}$] ++ (1,0) coordinate(a2);
\draw (a2) -- ++ (1.5,0) to[cI,l=$\frac{P_i}{v_i}$] ++(0,-3) --++(-1.5,0) coordinate (a3);
\node [ground] at (a3){};
\draw (a3) --++ (-3,0) coordinate(a4);
\draw (a4) -- (0,0);
\draw (a3) to [C,invert,*-*,l=$C_i$] (a2);
\draw (a4) to [D] (a1);
\draw (7.9,3) to (10,3);
\draw[very thick] (10,4) -- (10,-1);
\draw (7.9,0) to (10,0);
\draw (6.5,3) to [short,i=$I_{o,i}$] (8,3);

\node at (6.5,3.2){$v_{i}$};
\node at (9.5,2){${\color{red}\ts{CPL}}$};
\node at (8.2,1.5) [rectangle,minimum size=18mm,red,dashed,draw] {};
\end{circuitikz}
        }
        \caption{\textit{Top}: Meshed DC microgrid with $n$ number of nodes. \textit{Bottom}: Simplified node circuit of \ith node modelled as a dc-dc buck converter connected in parallel to a local constant power load.} 
        \label{fig:network} 
\end{figure}
This paper considers the regulation problem of an islanded meshed DC Microgrid with local CPLs, see Fig.~\ref{fig:network}. In order to properly introduce the problem, this section includes preliminaries from graph theory that are necessary to rigorously derive the dynamic model of the system.

The Microgrid network is represented by a connected, undirected, meshed graph $\mc{G} = (\mc{M},\mc{E})$, where $\mc{M}\coloneqq \{1,\ 2,\dots,n\}$ is the set of nodes, representing a collection of renewable energy source (RES) units interfaced by buck converters and local loads.{ We assume that there exist sufficient storage capacity at the output of each RES unit such that the input of each converter can be considered a constant voltage source. This is a common approach in the literature, \eg in recent studies  \cite{moradi2025robust2,malan2024passivity,ferguson2023increasing,moradi2025robust,chen2022distributed,sarrafan2022novel}}. Then, the set $\mc{E} \subseteq \mc{M} \times \mc{M}$ is the set of unordered pair of nodes, or edges. For $i,j \in \mc{M}$, $i \neq j$ the set $\{i,j\}$ denotes an unordered edge and depicts a connection line between the \ith and \jth power converters of the Microgrid. For the remaining of the paper, each nodal subsystem is indexed with the subscript $i$, and each neighbour of the \ith node is indexed by $j$. The topology of the graph $G$ is represented by the weighted adjacency matrix $A(R) \in \mbb{R}^{n \times n}$, where each element $\alpha_{ij} = R^{-1}_{ij}$ denotes the admittance of each edge, or connection line, between the nodes $i$ and $j$. In the case where the edge $(i,j)$ is not incident then $\alpha_{ij}=0$. Therefore, the full topology of the network can be represented by the Laplacian matrix,
\begin{equation}
\mc{L} =[A(R) \mathds{1}_n] - A(R).
\end{equation}
Utilising the Laplacian matrix $\mc{L}$, we introduce a set containing the neighbours of each nodal subsystem 
\begin{equation}
\mc{N}_i \coloneqq \{j \in \mc{M} \st \mc{L}_{ij} \neq 0, \ i \neq j\}.
\end{equation}
Now we are in position to formulate the dynamic model of the Microgrid system. As shown in Fig.~\ref{fig:network}, the power consumption in the network takes the form of local constant power loads connected to the output of each \ith DC-DC buck converter. Applying the Kirchhoff laws yield the average network dynamics
{
\begin{subequations}\label{eq:system_open_loop_model}
\begin{align}
[L] \dot{I} &= [E]u - r_{L} I - v \label{eq:system_open_loop_model_current} \\ 
[C] \dot{v} &=  I - I_{o} \label{eq:system_open_loop_model_voltage}
\end{align}
\end{subequations}
where $I_{o} \st \mbb{R}^{n} \to \mbb{R}^n$ is the injected converter current given by
\begin{equation}
I_{o} = \mc{L}v + [v]^{-1}P.
\end{equation}
In the above, $C,L \in \mbb{R}^{n}$ are vectors collecting the inner inductances and output capacitances of all buck converters, $r \in \mbb{R}^{n \times n}$ is a diagonal matrix collecting the parasitic resistances, $E \in \mbb{R}^{n}$ collects the converter input voltages, while $P \in  \mbb{P} \subset R^n$ denotes the power demand vector. In this study it is assumed that the nodal load demand is bounded in the set $\mbb{P}\coloneqq \{ P_i \in \mbb{R} \st  0 \leq P_i \leq P_{\ts{max},i}, \ \forall i \in \mc{M} \}$ for some known $ P_{\ts{max},i} \in \mbb{R}_{>0}$. Then, the pair $(I,v) \in \mbb{R}^n$ are the converter inner current and output capacitor voltage, representing the system states. The control input takes the form of the duty-ratio of the converter switching elements, where for each node $i \in \mc{M}$ it holds that $u_i \in [0,1]$.} Observing the system dynamic model, it becomes evident that the state $v=0$ results in a discontinuity at the vector field, potentially threatening the stability of the open-loop system. Indeed, the destabilizing behaviour introduced by CPLs has been extensively studied and reported in the literature, the interested reader is referred to \cite{liu2021comprehensive,michos2023robust}. Furthermore, another well-established problem is that this type of load introduces high voltage transients, that can exceed the operation limits of the converter causing extensive damage to the power electronics components. In order to address the aforementioned issues, the next section introduces a decentralized controller that enforces system operation in predefined subset of the state-space, centred around a rated voltage. To this aim, we invoke the following assumption concerning a shared rated voltage of each nodal subsystem.
\begin{assumption}\label{ass:rated_voltage}
Every power converter is required to operate around a common, rated voltage $v^o$, \ie $v_i^o = v_j^o$, for any $(i,j) \in \mc{E}$.
\end{assumption}
Using Assumption \ref{ass:rated_voltage} we can change coordinates of (\ref{eq:system_open_loop_model_voltage}) to $\tilde{v} = v - v^o$, yielding the shifted dynamic model
\begin{equation}\label{eq:system_shifted_model}
[C] \dot{\tilde{v}} =  I - \mc{L}\tilde{v} - [\tilde{v}+v^o]^{-1}P,
\end{equation}
The shifted dynamics will be used to enforce a desired uniform state constraint around the rated voltage. 
\subsection{Control Objectives}\label{ssection:control_objectives}
In order to counteract the effects of the CPL, this paper proposes a decentralized controller to regulate the shifted nodal voltages to a desired reference vector $r \in \mbb{R}^n$. The control objectives can be described as
\begin{itemize}
\item  $\lim_{t \to \infty} I(t) = \bar{I}$ 
\item $\lim_{t \to \infty} \tilde{v}(t) = r$
\item $\norm{\tilde{v}_i(t)} \leq \bar{v}_i, \ \forall t\geq0 \ts{ and } \forall i \in \mc{M}$
\end{itemize}
where $\bar{v}_i$ characterizes an \textit{a priori} defined uniform bound around the origin. It is implicitly assumed that $|\bar{v}_i|< v_i^o$.
{
\section{Inner-loop current controller}
This section describes the control design for the inner-loop converter current dynamics given by (\ref{eq:system_open_loop_model_current}). Since this study is focused on the topic of voltage regulation, we adopt the commonly used proportional-integral (PI) controller. This allows us to demonstrate the ability of the proposed voltage controller, as described in the following sections, to operate as part of the widely used current-voltage cascaded approach. Considering the duty ratio as the control input to the current dynamics, we adopt the following PI control law,
\begin{align}
u &= [E]^{-1}\left(v-[g_p]\left(I-\bar{I}\right)+ \sigma_I \right)  \\
\dot{\sigma}_I &= -[g_I]\left(I-\bar{I} \right)
\end{align}
where $g_p,\ g_I\in \mbb{R}^n_{>0}$ are strictly positive controller gains and $\bar{I} \in \mbb{R}^n$ is the desired reference. Then, the closed-loop form of the inner current subsystem takes the linear form,
\begin{subequations}\label{eq:current_closed_loop}
\begin{align}
[L] \dot{I} &= -\left([g_p]+r_L\right)\left(I-\bar{I}\right)+ \sigma_I \\
\dot{\sigma}_I &= -[g_I]\left(I-\bar{I} \right)
\end{align}
\end{subequations}
\begin{proposition}\label{prop:current_stability}
For all $i \in \mc{M}$, then the converter inner current dynamics (\ref{eq:current_closed_loop}) admit an asymptotically stable equilibrium at $\bar{I}$.
\end{proposition}
\begin{proof}
Consider the continuously differentiable quadratic energy function $V_I \st \mbb{R}^n \times \mbb{R}^n \to \mbb{R}$ given by
 \begin{equation}
  V_{I}\left(I-\bar{I},\sigma_I\right) =    \begin{bmatrix}
 I-\bar{I} \\
 \sigma_I 
  \end{bmatrix}^{\top}
  \begin{bmatrix}
  \frac{1}{2}[L] && 0 \\
 0 &&  \frac{1}{2}[g_I]^{-1} 
  \end{bmatrix}
    \begin{bmatrix}
 I-\bar{I} \\
 \sigma_I 
  \end{bmatrix}
 \end{equation}
where $V(0,0)=0$ and $V\left(I-\bar{I},\sigma_I\right) >0$ for all $I-\bar{I} \neq 0, \sigma_I \neq 0$. The time derivative $\dot{V}$ is computed as
\begin{align*}
\dot{V}_I &= \left(I-\bar{I}\right)^{\top}[L]\dot{I} + \sigma_I^{\top}[g_I]^{-1} \dot{\sigma}_I  \\
&= -  \left([g_p]+r_L\right)\left(I-\bar{I}\right)^2 \\
& \leq 0,
\end{align*}
that is $\dot V$ is non-positive and vanishes only at $I=\bar{I}$. Therefore, following \cite[Theorem 4.4]{Khalil2002a}, the function $V_I$ is a Lyapunov function for the system and the inner current dynamics given by (\ref{eq:current_closed_loop}) admit an asymptotically stable equilibrium point at $I=\bar{I}$. This concludes the proof.
\end{proof}
As a result of Proposition \ref{prop:current_stability}, the inner current subsystem converges to $\bar{I}$ as $t \to \infty$, satisfying the first control objective of Section II-A.
}
\section{Proposed Nonsmooth Voltage Controller}
This section describes the proposed nonsmooth voltage controller designed to meet the objectives outlined in Section \ref{ssection:control_objectives}.  Specifically, it is desired to construct a robustly positive invariant set $\mc{S}$ under the state trajectory, such that for any initial state $v(0) \in \mc{S}$, the solution will remain within  $\mc{S}$ for all $t\geq0$ and $P \in \mbb{P}$. { In this study we adopt a \textit{driving-driven} cascaded system approach, enforcing a time-scale separation \cite{Khalil2002a} between (\ref{eq:system_open_loop_model_current}) and (\ref{eq:system_open_loop_model_voltage}). This allows the study of the nodal system in a two time-scale analysis. This can be formalized using nondimensionalization analysis by adopting the following assumption on the selection of the inner current controller parameters.
\begin{assumption}[Time-scale separation]\label{ass:time_scales}
The nodal inner current controller parameters satisfy
\[
\max_{i \in \mc{M}} \left\{ \frac{L_i}{g_{p,i}+r_{L,i}}, \ \frac{1}{g_{I,i}} \right\} \ll \min_{i \in \mc{M}}\left \{ \frac{C_i P_{\ts{max},i}}{\left(\bar{I}_{\max,i}\right)^2} \right\}
\]
\end{assumption}
The following sections will establish the necessary results derive a maximum nodal reference current $\bar{I}_{\max,i}$.  In its essence, this approach allows the consideration of the inner converter current as constant and equal to the respective reference in the voltage subsystem analysis.
}

\subsection{Decentralized control design}

Initially, we write each subsystem's shifted nodal dynamics considering a two time-scale approach enforced by Assumption \ref{ass:time_scales}. This allows to study the converter inner current reference as a control input to the dynamics, yielding
\begin{equation}\label{eq:nodal_model}
C_i \dot{\tilde{v}}_i =  \bar{I}_i - \mc{L}_{ii}\tilde{v}_i - \frac{P_i}{\tilde{v}_i+v_i^o} - \sum_{j\in \mc{N}_i} \mc{L}_{ij} \tilde{v}_j.
\end{equation}
In order to introduce boundedness of the system solution in a desired set, we propose the following decentralized control law $\bar{I}_i \st \mbb{R}\times \mbb{R} \to \mbb{R}$,
\begin{subequations}\label{eq:control_law}
\begin{align}
\bar{I}_i &= - K_i\tilde{v}_i + M_i \sigma_i \label{eq:control_law_1} \\
\dot{\sigma}_i &= k_{I,i} \left(h_i(\sigma_i) - \sigma_i^2\right)\left(r_i- \tilde{v}_i\right)\label{eq:control_law_2}
\end{align}
\end{subequations}
where $K_i,k_{I,i},M_i \in \mbb{R}_>0$ are the controller tuning parameters. Then, the function $h_i \st \mbb{R} \to \mbb{R}$ is given by
\begin{equation}\label{eq:nonsmooth_function}
h_i(\sigma_i) = \begin{cases}
\frac{1}{\sigma_i^2}, \ \ts{if} \ |\sigma_i| \geq \varepsilon \\
\frac{1}{\varepsilon^2},\ \ts{otherwise}
 \end{cases}
\end{equation}
where $\varepsilon \in (0,1]$ is a chosen strictly positive threshold. Therefore, the control law incorporates a switching function, with switching condition being passing through a point of the state space. The following sections will show that employing such function significantly enhances the system performance and convergence time. Furthermore, sufficient conditions will be formulated such that the above voltage control law achieves both control objectives of Section \ref{ssection:control_objectives} and at the same time ensures fast convergence to desired voltage references. {It is necessary to note that the proposed control law solely depends on locally available information, without requiring communication exchange among the nodes. The following sections will provide analytic guidelines in choosing the controller parameters, without requiring knowledge of the network topology.}
\begin{remark}
It is important to highlight that the reference voltage vector $r$ is assumed to be a known parameter that can either be computed from a supervisory layer or simply incorporate a droop controller function. This study focus is to introduce a controller for the power converter current and voltage dynamics, while supervisory control schemes fall beyond the scope of this work but can be very easily combined with the proposed approach. 
\end{remark}
\subsection{Lipschitz Continuity}

Even though the control law given by (\ref{eq:control_law}) provides desirable properties for the closed-loop system, it incorporates the non-smooth function $h_i$. Therefore, it is necessary to ensure that a unique solution of the closed loop system exists, at least, locally. We define a canditate RPI set
\begin{equation}\label{eq:invariant_set}
\mc{S}_i \coloneqq \left\{\tilde{v}_i,\sigma_i \in \mbb{R} \st  -\bar{v}_i - \delta_i \leq \tilde{v}_i \leq \bar{v}_i, \ \norm{\sigma_i} \leq 1\right\}.
\end{equation}
where $\delta_i > 0$ is a chosen parameter that modifies the shifted voltage lower bound. It is noted that the necessity for employing $\delta_i$ stems from the existence of CPLs in the network. This is formally demonstrated in the sequel, when we deduce conditions such that $\mc{S}_i$ is indeed an RPI set. 

Before establishing uniqueness and existence of a solution we include here a proof for a preliminary result regarding operations with Lipschitz functions.
\begin{lemma}\label{lem:Lipschitz_properties}
Let $f_1\st \mbb{R} \to \mbb{R}$ and $f_2\st \mbb{R} \to \mbb{R}$ be two Lipschitz continuous functions with Lipschitz constants $\Lambda_1$ and $\Lambda_2$ respectively. Then, $F = f_1 +f_2$ and $H = f_1 f_2$ are also continuous Lipschitz.
\end{lemma}
\begin{proof}
First we show that the Lipschitz property is preserved through addition. It holds that,
\begin{align*}
\left|F(x) - F(y) \right| &=\left| f_1(x)- f_1(y) +f_2(x) - f_2(y)  \right|, \\
&\leq  \left| f_1(x)- f_1(y)\right| +  \left|f_2(x) - f_2(y)  \right|,  \\
&\leq (\Lambda_1+\Lambda_2)\left| x-y \right|.
\end{align*}
Thus $F$ is Lipschitz with Lipschitz constant  $\Lambda_1+\Lambda_2$. Then, for the second case, we use the fact that $f_1, \ f_2$ are real-valued, \ie there always exist some $\delta_1,\delta_2 >0$ such that  $ \left|f_1(x)\right| \leq \delta_1$ and $ \left|f_2(x)\right| \leq \delta_2$. Then,
\begin{align*}
&\left|H(x) - H(y) \right|= \\
&=\left| f_1(x)f_2(x)- f_1(y) f_2(y) + f_1(x)f_2(y)-f_1(x)f_2(y)  \right|, \\
&\leq \left|  f_1(x) \right|  \left|  f_2(x) - f_2(y) \right| +  \left|  f_2(y) \right|  \left| f_1(x)- f_1(y)\right|,\\
& = (\delta_1\Lambda_2 +\delta_2\Lambda_1) |x-y|.
\end{align*}
Therefore $H$ is  is Lipschitz with Lipschitz constant  $(\delta_1\Lambda_2 +\delta_2\Lambda_1)$. This concludes the proof.
\end{proof}
This Lipschitz property of the closed-loop dynamics is ensured in the following result.
\begin{lemma}\label{lem:Lipschitz_system}
Consider the nodal dynamics (\ref{eq:nodal_model}) for all $i \in \mc{M}$, then (\ref{eq:nodal_model}) is locally Lipschitz continuous in the set $\mc{S}_i$ defined in (\ref{eq:invariant_set}).
\end{lemma}
\begin{proof}
It is straighforward to show that every linear term in (\ref{eq:nodal_model}) and (\ref{eq:control_law_1}) is a Lipschitz continuous functions. In addition the CPL term is also Lipschitz continuous in the set $\mc{S}_i$, since by design it holds that $|\bar{v}_i|\leq v_i^o$ and $\bar{v}_i \in \partial \mc{S}_i$. Exploiting Lemma \ref{lem:Lipschitz_properties}, we only need to show that the non-smooth function (\ref{eq:nonsmooth_function}) is Lipschitz continuous. We distinguish three cases according to the switching condition.
\begin{case}
 $|x|\geq \varepsilon$ and $|y| \geq \varepsilon$ 
\end{case}
From the definition,
\begin{align*}
\left|h(x) - h(y) \right| &= \left|\frac{1}{x^2} -  \frac{1}{y^2}\right|  \leq \left| \frac{y^2-x^2}{\varepsilon^4}\right| \leq \frac{2}{\varepsilon^4}\left| x - y\right|,
\end{align*}
where we have used the fact that $|(y-x)(y+x)| \leq 2|y-x|$, when both variables satisfy $|y| \leq 1 $ and $|x| \leq 1 $.
\begin{case}
 $|x| \geq \varepsilon$ and $|y| < \varepsilon$ 
\end{case}
Similarly to the previous case we use the definition
\begin{align*}
\left|h(x) - h(y) \right| = \left|\frac{1}{x^2} -  \frac{1}{\varepsilon^2}\right| \leq \left|\frac{x^2-y^2}{\varepsilon^2 x^2}\right| \leq \frac{2}{\varepsilon^4} \left| x-y\right|
\end{align*}
\begin{case}
 $|x| < \varepsilon$ and $|y| < \varepsilon$ 
\end{case}
Finally, by substituting the value of the function in this interval we obtain,
\begin{align*}
\left|h(x) - h(y) \right| =  \left|\frac{1}{\varepsilon^2} -  \frac{1}{\varepsilon^2}\right| = 0
\end{align*}
Hence, $h(\cdot)$ is locally Lipschitz continuous function in $\mc{S}_i$ with Lipschitz constant $\frac{2}{\varepsilon^4}$. Therefore, by Lemma \ref{lem:Lipschitz_properties}, the closed loop dynamics are also locally Lipschitz continuous and attain a unique solution in $\mc{S}_i$.
\end{proof}

The above result shows that despite the non-smoothness introduced by the switching function of the controller, the dynamics remain locally Lipschitz continuous in the set of interest.

\subsection{Boundedness of the state trajectory}

\begin{figure}
\centering
\includegraphics[width=0.7\linewidth]{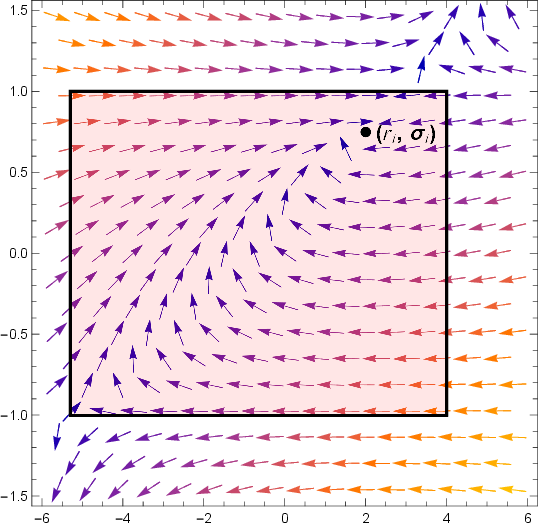}
\caption{Example of a vector field behaviour for single node connected to a CPL. The proposed controller enforces positive invariance of the set $\mc{S}_i$ depicted in light red, with $-5.3 \leq \tilde{v}_i \leq 4$.}
\label{fig:RPI_set}
\end{figure}

In most power electronic applications, constraints arise naturally in the form of power converter operating limits. Accommodating such constraint requirements within the control design process is particularly important in the presence of CPLs. This type of loads are known to act as a negative impedance, compromising the system damping properties and introducing a destabilising behaviour. To address this problem, the following result utilizes tools from the geometric control theory to establish positive invariance of the set $\mc{S}_i$ defined in (\ref{eq:invariant_set}).
\begin{proposition}\label{prop:bound}
Consider the nodal dynamics in (\ref{eq:system_shifted_model}), where at time $t=0$ the initial state satisfies $(\tilde{v}_i(0),\sigma_i(0)) \in \mc{S}_i$. By selecting the controller parameters to satisfy
\begin{equation}\label{eq:feedback_condition}
K_i \geq \frac{P_{\ts{max},i}}{\delta_i(v_i^o - \bar{v}_i - \delta_i)}, 
\end{equation}
$M_i >0$ and $k_{I,i} >0$, then for all $i \in \mc{M}$ and $t \geq 0$ it holds that $\left(\tilde{v}_i(t),\sigma_i(t) \right) \in \mc{S}_i$, with $\bar{v}_i = \frac{M_i}{K_i}$.
\end{proposition}
\begin{proof}
At the subspace of the nodal dynamics, the candidate robustly positive invariant set $\mc{S}_i $ forms a rectangular set defined by the vertices $\left(-\frac{M_i}{K_i} - \delta_i ,1\right), \ \left(-\frac{M_i}{K_i} - \delta_i,-1\right), \ \left(\frac{M_i}{K_i},-1\right), \ \left(\frac{M_i}{K_i},1\right)$. In order to prove the claim of the proposition, we are interested in the product of the closed-loop system vector field and the normal vector field on the boundary of the candidate set. By construction, the boundary of $\mc{S}_i$ is characterized by the intersection of four halfspaces defined as
\begin{align*}
\mathscr{H}_1 &\coloneqq \left\{\tilde{v}_i,\sigma_i\in \mbb{R} \st -\frac{M_i}{K_i} - \delta_i  \leq \tilde{v}_i \leq \frac{M_i}{K_i}, \ \sigma_i = 1  \right\} \\
\mathscr{H}_2 &\coloneqq \left\{\tilde{v}_i,\sigma_i\in \mbb{R} \st \tilde{v}_i = \frac{M_i}{K_i}, \ \norm{\sigma_i} \leq 1  \right\} \\
\mathscr{H}_3 &\coloneqq \left\{\tilde{v}_i,\sigma_i\in \mbb{R} \st -\frac{M_i}{K_i} - \delta_i \leq  \tilde{v}_i \leq \frac{M_i}{K_i}, \ \sigma_i = -1 \right \} \\
\mathscr{H}_4 &\coloneqq \left\{\tilde{v}_i,\sigma_i\in \mbb{R} \st \tilde{v}_i = -\frac{M_i}{K_i} - \delta_i, \ \norm{\sigma_i} \leq 1 \right \} \\
\end{align*}
We examine the inner product of the closed loop system vector field
\begin{equation*}
F = 
\begin{bmatrix}
- K_i\tilde{v}_i + M_i \sigma_i - \mc{L}_{ii} \tilde{v}_i - \frac{P_i}{\tilde{v}_i+v_i^o} - \sum_{j\in \mc{N}_i} \mc{L}_{ij} \tilde{v}_j \\
k_{I,i} \left(h_i(\sigma_i) - \sigma_i^2 \right) \left(r_i- \tilde{v}_i\right)
\end{bmatrix}
\end{equation*}
with the normal vector fields $\frac{\partial}{\partial \tilde{v}_i}$ and $\frac{\partial}{\partial \sigma_i}$ evaluated on each of the halfspaces defined above. In the first case this yields,
\begin{equation*}
\left. \left\langle F, \frac{\partial}{\partial \sigma_i} \right \rangle \right |_{\left(\tilde{v}_i,\sigma_i \right) \in \mathscr{H}_1 } \leq  k_{I,i} (1-1)\left(r_i + \frac{M_i}{K_i}\right) = 0.
\end{equation*}
It it trivial to show that the same result holds when considering the inner product on $\mathscr{H}_3$. Then, investigating the second half-space, the inner product yields,
\begin{align*}
&\left. \left \langle F,  \frac{\partial}{\partial \tilde{v}_i} \right \rangle \right |_{\left(\tilde{v}_i,\sigma_i \right) \in \mathscr{H}_2 }  \\ 
& \qquad=- M_i + M_i \sigma_i - \frac{P_i}{\frac{M_i}{K_i} + v_i^o} - \mc{L}_{ii} \frac{M_i}{K_i} -  \sum_{j\in \mc{N}_i} \mc{L}_{ij} \tilde{v}_j, \\
& \qquad \leq  - \left( \mc{L}_{ii} \frac{M_i}{K_i} + \sum_{j\in \mc{N}_i} \mc{L}_{ij} \tilde{v}_j \right) \\
& \qquad \leq 0
\end{align*}
In the above, the last inequality follow from the fact that we consider the boundary points of set $\mc{S}$. Therefore, it holds that $\tilde{v}_i = \frac{M_i}{K_i} \geq \tilde{v}_j$ and the sign of the summand with the diagonal element dominates the sum of the off-diagonal elements. 

For the last case, one may notice the effect of the CPL on the network dynamics. The inner product between the normal vector field on $\mathscr{H}_4$ and $F$ results in 
\begin{align*}
&\left. \left \langle F,  -\frac{\partial}{\partial \tilde{v}_i} \right \rangle \right |_{\left(\tilde{v}_i,\sigma_i \right) \in \mathscr{H}_4 } \\
& \qquad =  K_i \left( -\frac{M_i}{K_i} - \delta_i \right)  + M \sigma_i  + \frac{P_i}{-\frac{M_i}{K_i} - \delta_i + v_i^o}  \\
& \quad \qquad + \mc{L}_{ii} \left( -\frac{M_i}{K_i} - \delta_i \right) + \sum_{j\in \mc{N}_i} \mc{L}_{ij} \tilde{v}_j \\
& \qquad  \leq - K_i \delta_i + \frac{P_i}{-\frac{M_i}{K_i} - \delta_i + v_i^o}
\end{align*}
From the above, one can deduce a sufficient condition on the relation between the controller gain $K_i$ and the desired lower bound extension $\delta_i$ as,
\begin{equation}
K_i \geq \frac{P_{\ts{max},i}}{\delta_i(v_i^o - \bar{v} - \delta_i)}, 
\end{equation}
Then, following Lemma \ref{lem:Lipschitz_system} and applying the Bony-Brezis theorem on positive invariant sets, the inner product between the system vector fields and the normal vector at every point on the boundary set $\partial \mc{S}_i$ is non-positive, and therefore the set $\mc{S}_i$ is positive invariant under the solution of the system dynamics. This concludes the proof.
\end{proof}
{
\begin{corollary}
For each node $i \in \mc{M}$ the reference inner converter current $\bar{I}_i$ is bounded at all times as $\bar{I}_i \in \{\bar{I}_i \in \mbb{R}^n \st -K_i v_i +M_i \sigma_i, \ (v_i,\sigma_i) \in \mc{S}_i \} $ .
\end{corollary}
}
For any bounded consideration of the load demand, the voltage is guaranteed to remain in a \textit{a priori} defined neighbourhood of the rated voltage. The intuition behind this property is that for any trajectory originating in $\mc{S}_i$, the integrator state dynamics admit an equilibrium point on the boundary of the desired set where $h(\sigma) = 1$. Leveraging the continuity property of the system, the integrator trajectory can never leave the set and thus enforces a type of bounded-input bounded-output property on the voltage dynamics. The behaviour of the closed loop vector field for a single node system is depicted in Fig.~\ref{fig:RPI_set}.

 {The proof of Proposition \ref{prop:bound} reveals an additional trade-off between the outer-approximation of the desired constrain set and the magnitude of the nodal feedback gain $K_i$. Specifically, a relaxation of the lower bound by a scalar $\delta_i$ is required to counteract the effect of the CPL. It is revealed that, smaller values of $\delta_i$, \ie better approximation of the desired set, require larger $K_i$ and vice versa. Nevertheless, it is important to highlight that arbitrary small values of $\delta_i$ can be achieved in practice without having a large impact on the feedback gain; this will also be demonstrated by the parameter selection in Sections V and VI.  }
\subsection{Stability Analysis}

Having established the boundedness property of the closed-loop dynamics, we still need to guarantee that the nodal state converges to a desired equilibrium pair $(\tilde{v}_i^*,\sigma_i^*)$, where for some $P_i \in \mbb{P}$ the equilibrium map of the system is given by
\begin{subequations}
\begin{align}
\sigma_{i}^* &=  \nonumber \\ 
&\ts{sat}\left\{\frac{ \left(K_i+ \mc{L}_{ii}\right)r_i + \frac{P_i}{r_i+v_i^o} + \sum_{j\in \mc{N}_i} \mc{L}_{ij} r_j}{M_i},-1,1\right\} \\
\tilde{v}_i^* &= \ts{sat}\left\{ r_i,-\frac{M_i}{K_i}-\delta_i,\frac{M_i}{K_i}\right\}
\end{align}
\end{subequations}
From the above it directly follows that one may use the equilibrium map to compute the respective reference of the integrator state according to the shifted voltage reference. In order to derive sufficient conditions for the stability of the closed-loop dynamics, we can exploit the fact that the uncertainty only appears in the voltage differential equation. Considering that the integrator is an artificial state, then we can initialize the network dynamics in the subspace of the state-space that follows the equilibrium map of the voltage state, \ie it is sufficient to show that the network dynamics are asymptotically stable in the subspace
\begin{equation}\label{eq:Omega_Set}
\Omega \coloneqq  \left\{(\tilde{v},\sigma) \in \mc{S} \st M\sigma = (K+ \mc{L})\tilde{v} + \left[\tilde{v}+v^o\right]^{-1}P  \right\}
\end{equation}
By definition, it holds that $\Omega \subseteq \mc{S}$. The stability w.r.t. $\Omega$ of the proposed controller is established in the following result.
\begin{theorem}[Stability of the shifted nodal dynamics]\label{thm:voltage_stab}
Consider the closed-loop network dynamics given by
\begin{subequations}\label{eq:network_closed_loop}
\begin{align}
[C] \dot{\tilde{v}} &= - (K+\mc{L}) \tilde{v} + M \sigma -\left[\tilde{v}+v^o\right]^{-1}P. \\
M \dot{\sigma} &= [k_I] \left[h(\sigma) - \sigma^2\right](r-x)
\end{align}
\end{subequations}
If for all $i \in \mc{M}$, it holds that $k_{I,i} > 0$ and the controller gain parameter vector is chosen such that each respective element satisfies
\begin{equation} \label{eq:control_gain_condition}
K_i > \max\left\{\frac{P_{\ts{max},i}}{\delta_i(v_i^o - \bar{v} - \delta_i)}, \frac{P_{\ts{max},i}}{\left(v_i^o-\bar{v}_i- \delta_i \right)^2}\right\},
\end{equation}
and $\left(\tilde{v}(0),\sigma(0)\right) \in \Omega$, then $\phi(t,\tilde{v},\sigma,P) \in \Omega$ for any $P \in \mbb{P}$ and all $t>0$ and the network system admits an asymptotically stable equilibrium point in $\Omega$.
\end{theorem}
\begin{proof}
In order to show asymptotic stability of the network dynamics, we consider the candidate quadratic Lyapunov function
\[
V =  \left(\tilde{v} - r \right)^{\top} \frac{1}{2}[C] \left(\tilde{v} - r \right) +  \left(\sigma - \sigma^*(r) \right)^{\top} \frac{1}{2} \left(\sigma - \sigma^*(r) \right),
\]
with time derivative
\[\dot{V} =  \left(\tilde{v} -r \right)^{\top } \frac{d \tilde{v}}{dt} +\left(\sigma - \sigma^*(r) \right)^{\top } \frac{d \sigma}{dt}.
\]
Then, limiting the analysis only on the region of interest $\Omega$ and substituting, yields 
\begin{equation}\label{eq:inner_prod_proof}
\dot{V} = \left(\hat{K} (\tilde{v}-r) + ([\tilde{v}+v^0]^{-1}-[r+v^0]^{-1})P   \right)^{\top} \mathbf{A} \left(r-\tilde{v}\right),
\end{equation}
where  
\begin{align}
\mathbf{A} &=M^{-1} [k_I] \left[h(\sigma) - \sigma^2\right] \\
\hat{K} &= K+\mc{L}
\end{align}
We note that for any $\sigma \in \Omega$, it holds by construction that $\mathbf{A} \succ 0$ as a product of positive definite diagonal matrices. Therefore, positive definiteness of $\mathbf{A} $ implies that (\ref{eq:inner_prod_proof}) defines a inner product between two vectors. Hence, we need to formulate conditions such that this inner product is always negative. Since we already established the necessary, but not sufficient, condition that $\mathbf{A} \succ 0$, deducing negative definiteness of the derivative of the candidate Lyapunov function is reduced to examining the sign of the scalar expression
\begin{equation}
\beta = \left(\hat{K} (\tilde{v}-r) +  ([\tilde{v}+v^0]^{-1}-[r+v^0]^{-1})P  \right)^{\top}\left(r-\tilde{v}\right)
\end{equation}
or
\begin{multline}
\beta = P^{\top}  \left([\tilde{v}+v^0]^{-1}-[r+v^0]^{-1} \right)^{\top} \\
\left(r-\tilde{v}\right) - (\tilde{v}-r)^{\top} \hat{K}  (\tilde{v}-r) 
\end{multline}
Exploiting the symmetric structure this yields
\begin{equation}\label{eq:beta}
\beta \leq - (\tilde{v}-r)^{\top}  \mathbf{B}   (\tilde{v}-r)
\end{equation}
where 
\begin{align}
\mathbf{B} &= \hat{K} r + \hat{K}v^o - [{\tilde{v}+v^o}]^{-1}[P]
\end{align}
All that remains now is to establish conditions such that $\mathbf{B}$ is always positive definite. For this we can exploit the fact that $\mathbf{B} $ is sum of symmetric matrices and the only non-diagonal matrix is $\mc{L}$. Since, $\mc{L}$ is a Laplacian matrix, it holds that its eigenvalues are real and satisfy $0 = \lambda_1 < \lambda_2 < \dots < \lambda_n$. Therefore, by definition it holds that for any $ (\tilde{v}-r) \in \mbb{R}^n$
\begin{equation}
  (\tilde{v}-r)^\top \mc{L} (\tilde{v}-r) \geq 0,
 \end{equation}
and
\begin{align}
 (\tilde{v}-r)^\top \hat{K}  (\tilde{v}-r) &= (\tilde{v}-r)^\top \mc{L} (\tilde{v}-r) +   (\tilde{v}-r)^\top K  (\tilde{v}-r)  \nonumber \\ 
&\geq  (\tilde{v}-r)^\top K  (\tilde{v}-r).
\end{align}
Combined with the boundedness property established in Proposition \ref{prop:bound}, the above yield a worst-case scenario for (\ref{eq:beta}) as the scalar inequality,
\begin{equation}
K_i(v_i^o-\bar{v}_i - \delta_i) - \frac{P_i}{(v^o-\bar{v}_i - \delta_i ) } > 0
\end{equation}
or
\begin{equation}
K_i > \frac{P_i}{(v_i^o-\bar{v_i}- \delta_i)^2 } 
\end{equation}
Satisfying the above implies that $\dot{V} \leq 0$, where the derivative vanished only at the reference point $\tilde{v} = r$. Therefore, $V$ is a Lyapunov function for the system (\ref{eq:network_closed_loop}), the set $\Omega$ is positive invariant and the state converges to $(r,\sigma^*(r))$ in finite time. This completes the proof.
\end{proof}
\begin{remark}
The stability analysis revealed that it is possible to establish a condition on the tuning parameters such that the network dynamics admit an asymptotically stable equilibrium dictated by a desired reference value. It was shown that this holds true for any perturbation of the CPL demand satisfying an arbitrary known bound. It is important to highlight that these results are established for networks with purely constant power loads. This poses a significantly challenging case, as compared to assuming existence of constant resistive/current loads that have been shown, in some cases, to enhance the stability guarantees of the network, see for example \cite{xing2025distributed,cucuzzella2022voltage}.
\end{remark}
\begin{remark}
Another important point is that the proposed approach deals with the high transient problem induced by CPLs in two ways. Firstly, by imposing the existence of a positive invariant set around a rated voltage, imposing an over/under-voltage protection of the equipment.  Secondly, the non-smoothness of the integrator dynamics allows for significantly faster convergence compared to similar approaches in \cite{konstantopoulos2020state} or \cite{michos2023robust,michos2024dynamic}. This fact will also be verified in the results section.
\end{remark}
\begin{figure}[t]
	\centering
        \includegraphics[trim=6cm 3cm 5cm 2.5cm,clip,width=\columnwidth]{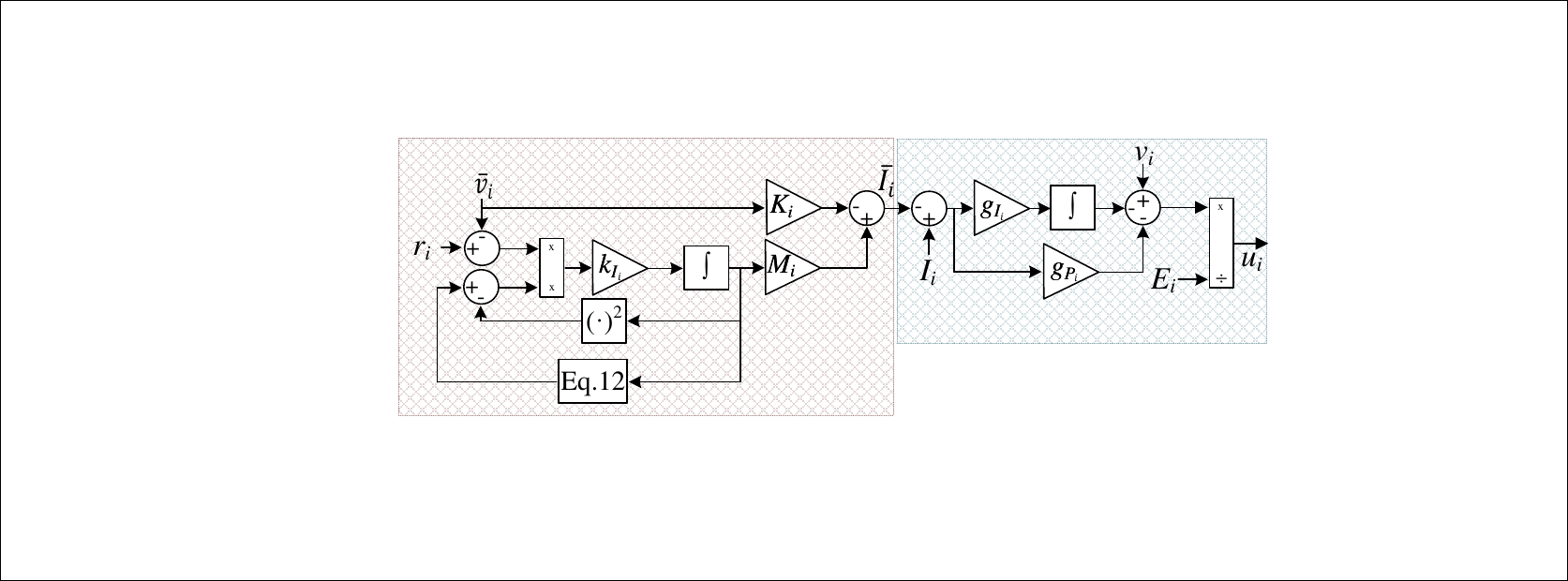}
        \caption{Proposed controller schematic.} 
        \label{fig:Controller_Schematic} 
\end{figure}
{

Finally, we deduce asymptotic stability of the cascaded dynamics. This is formalized by the following Theorem.

\begin{theorem}
Considering the closed-loop network dynamics given by (\ref{eq:current_closed_loop}) and (\ref{eq:network_closed_loop}) and the equilibrium set
\begin{equation}\label{eq:O_set}
\mc{O} \coloneqq \{I,\sigma_I,v,\sigma \in \mbb{R}^n \st I=\bar{I},\sigma_I=0, (v,\sigma) \in \Omega \},
\end{equation}
then the cascaded system admits an asymptotically stable equilibrium $(I,\sigma_I,v,\sigma) \in \mc{O}$ and the system trajectory satisfies $\lim_{t \to \infty}(I,\sigma_I,v,\sigma)(t) \in  \mc{O}$ for all $t>0$.
\end{theorem}
\begin{proof}
Asymptotic stability of the inner current subsystem with respect to the equilibrium $(\bar{I},0)$ was established by Proposition \ref{prop:current_stability}. Furthermore, Theorem \ref{thm:voltage_stab} establishes asymptotic stable equilibria of the voltage subsystem in (\ref{eq:Omega_Set}). Then, considering the inner current as the driving subsystem and the nodal voltage as the driven, application of \cite[Theorem 10.3.1]{isidori1985nonlinear} and \cite[Corollary 10.3.2]{isidori1985nonlinear} allows to deduce asymptotic stability of the cascaded dynamics with respect to the equilibrium set $\mc{O}$ given by (\ref{eq:O_set}).
\end{proof}

Having established the theoretic results of the previous section, the control system design procedure is outlined in the following algorithm

\begin{algorithm}[H]
  \caption{Control Design Procedure}
  \begin{algorithmic}[1]
    \STATE  Specify $\varepsilon \in (0,1]$ and the desired tolerance $\delta_i$ on the lower bound relaxation according to the case study specifications. 
    \STATE  Compute the feedback gain $K_i$ from (\ref{eq:control_gain_condition}) for each node $i \in \mc{M}$.
     \STATE Compute $M_i = \bar{v}_i \cdot K_i $, where  $\bar{v}_i$ is the desired upper bound for the nodal voltage.
      \STATE Design the controller according to the diagram presented in Fig.~\ref{fig:Controller_Schematic}.
  \end{algorithmic}
\end{algorithm}
}
\section{Experimental Results}

\begin{figure}[t]
	\centering
        \includegraphics[width=\columnwidth]{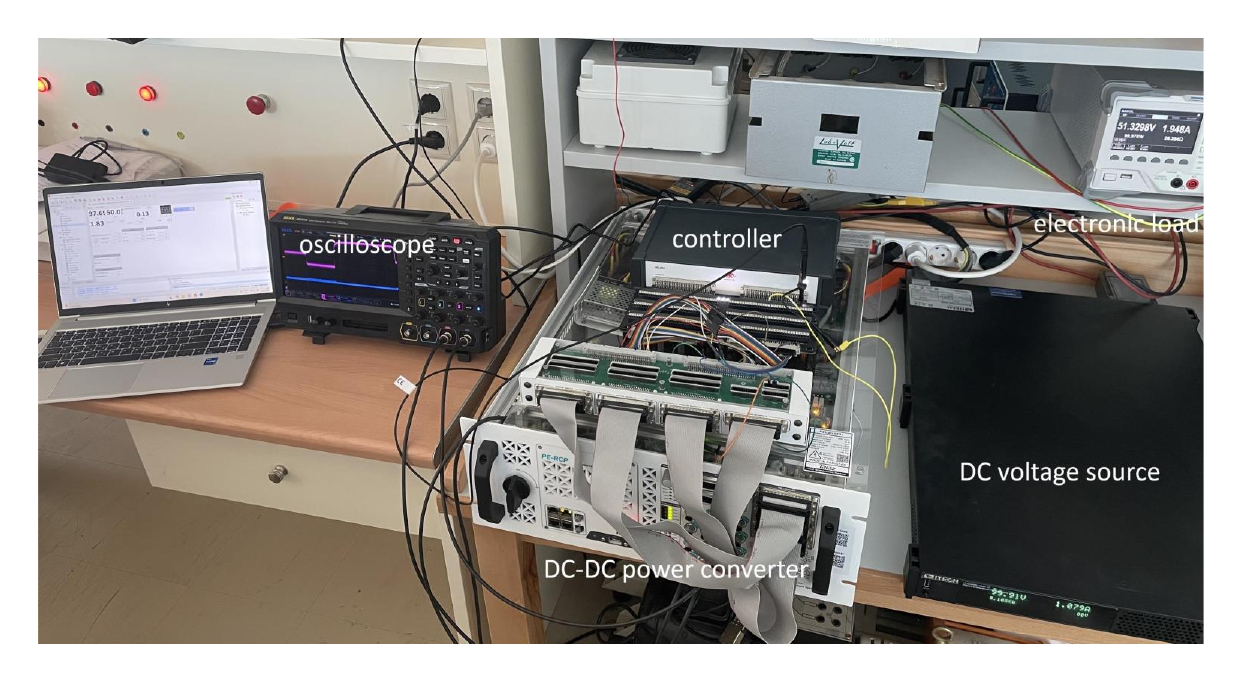}
        \caption{Experimental setup.} 
        \label{fig:setup} 
\end{figure}

In this section, the established theoretic results of previous sections are verified in an experimental setup. Using the \textit{PELab} system from \textit{Taraz Technologies}, a DC-DC buck converter is experimentally tested when connected to an electronic load, which acts as a CPL. The experimental setup is depicted in Fig.~\ref{fig:setup}, where the \textit{Typhoon HIL 404} is utilized for the control implementation. A comparison of the proposed approach is performed with the conventional saturated PI controller \cite{aguilar2021pi} and the bounded integral controller from \cite{konstantopoulos2020state}, allowing us to draw results on the operation in real-world conditions. The proposed controller tuning parameters are summarized in Table~\ref{tab:Experimental_res}. { The system parameters are selected to represent common values found in the literature of DC Microgrid control, $e.g.$ \cite{dragivcevic2013distributed,sadabadi2019scalable,shafiee2021robust}.} Implementation of the parameters results in a shifted voltage constraint set as $ 44V \leq \tilde{v} \leq 55V$. 
\begin{table}
\centering
\begin{tabular}{c|c}
Parameter & Value \\
\hline
C [$\mu F$] & $2200$\\
\hline
$k_{I,i}$ & $0.1$ \\
\hline
$K_{i}$ & $3$ \\
\hline
$M_i$ & $15$ \\
\hline
$\varepsilon_i$ & $0.1$ \\
\hline
$\delta_i$ & $1$ \\
\hline
\end{tabular}
\caption{Power converter and controller parameters of experimental setup.}
\label{tab:Experimental_res}
\end{table}
%
\begin{figure}
  \centering
    \subfloat[System response to a load change from $P=20 W$ to $P=150 W$ under the implementation of the proposed controller  \label{subfig-1:exp_load_nBIC}]{%
        \includegraphics[trim=2.1cm 2cm 0.5cm 3.7cm,clip,width=0.9\columnwidth]{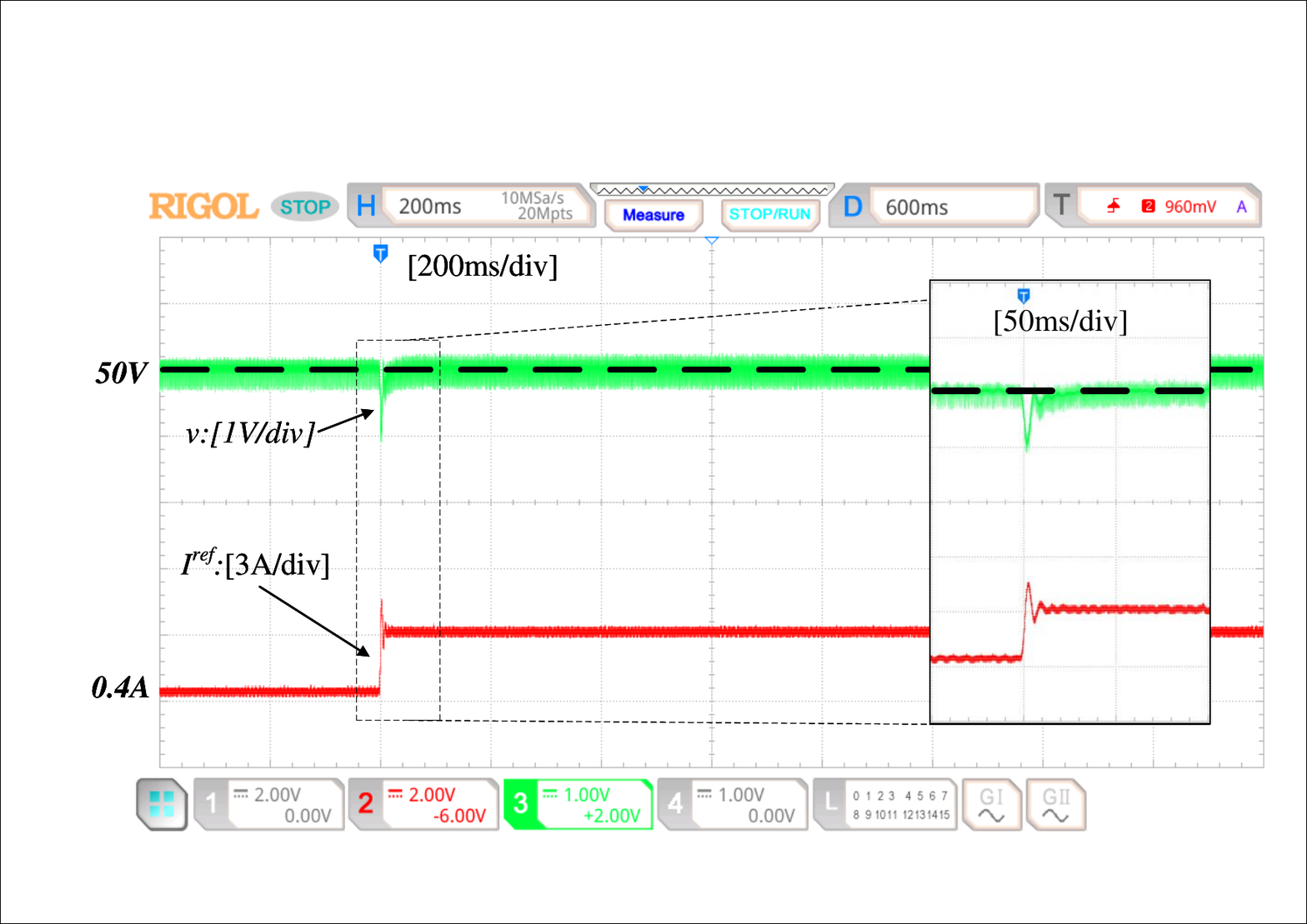}
    }
\\
    \subfloat[System response to a load change from $P=20 W$ to $P=150 W$ under the implementation of the controller in \cite{konstantopoulos2020state}. \label{subfig-2:exp_load_BIC}]{%
        \includegraphics[trim=2.1cm 2cm 0.5cm 3.8cm,clip,width=0.9\columnwidth]{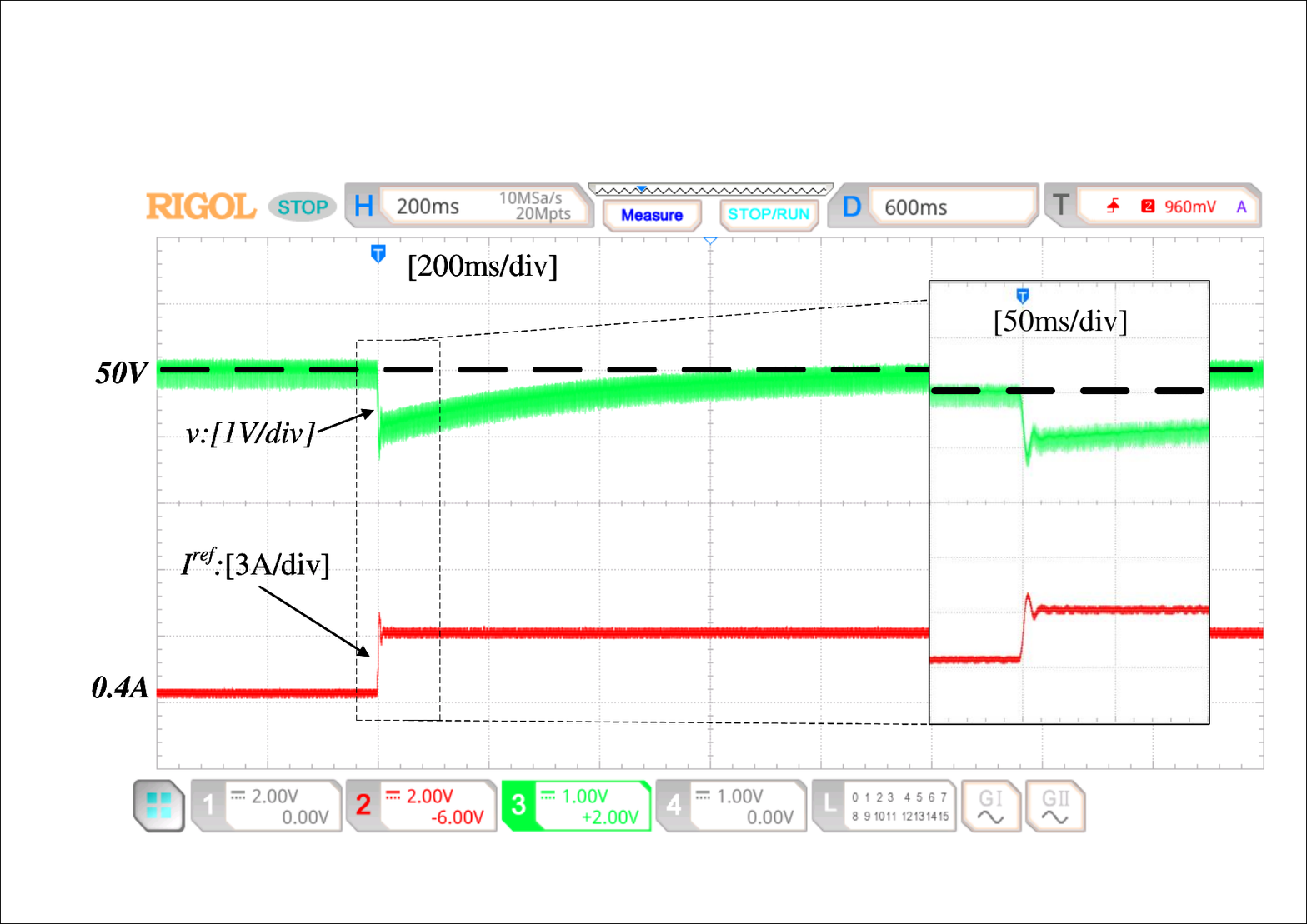}
    }
\\
    \subfloat[System response to a load change from $P=20 W$ to $P=150 W$ under the implementation of the conventional saturated PI controller. \label{subfig-2:exp_load_PI}]{%
        \includegraphics[trim=2.1cm 2cm 0.5cm 3.8cm,clip,width=0.9\columnwidth]{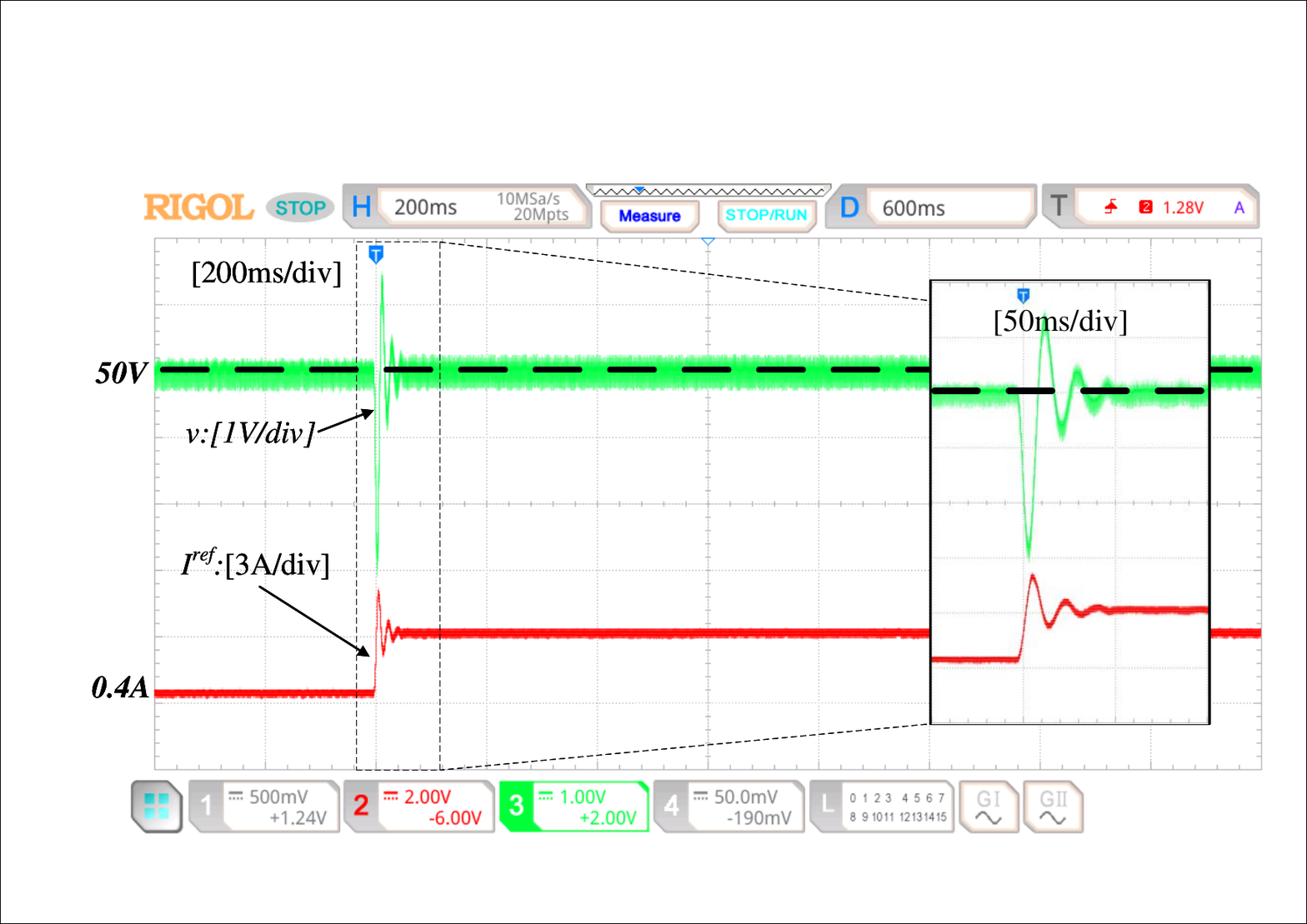}
    }
    \caption{{Comparison of the system response with respect to a change in CPL demand. Converter output voltage is depicted with \textit{green} and inner current as \textit{red}.}  }
    \label{fig:Experiment_Load_Change}
\end{figure}
\begin{figure}
  \centering
    \subfloat[System response to reference changes under the implementation of the proposed controller  \label{subfig-1:exp_ref_nBIC}]{%
        \includegraphics[trim=30.5cm 19cm 0.5cm 6.5cm,clip,width=0.95\columnwidth]{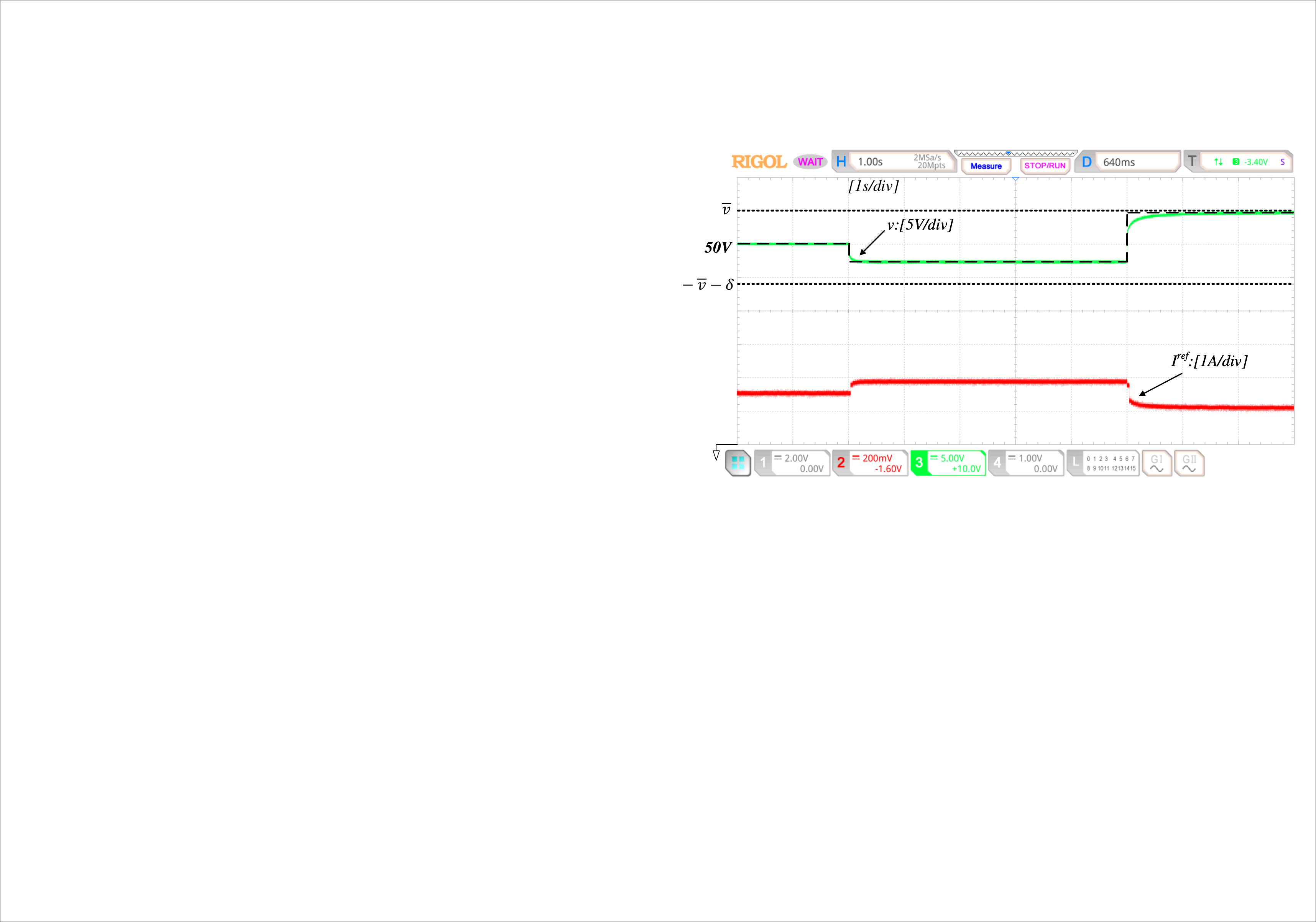}
    }
\\
    \subfloat[System response to reference changes under the implementation of the controller in \cite{konstantopoulos2020state}. \label{subfig-2:exp_ref_BIC}]{%
        \includegraphics[trim=30.5cm 19cm 0.5cm 6.5cm,clip,width=0.95\columnwidth]{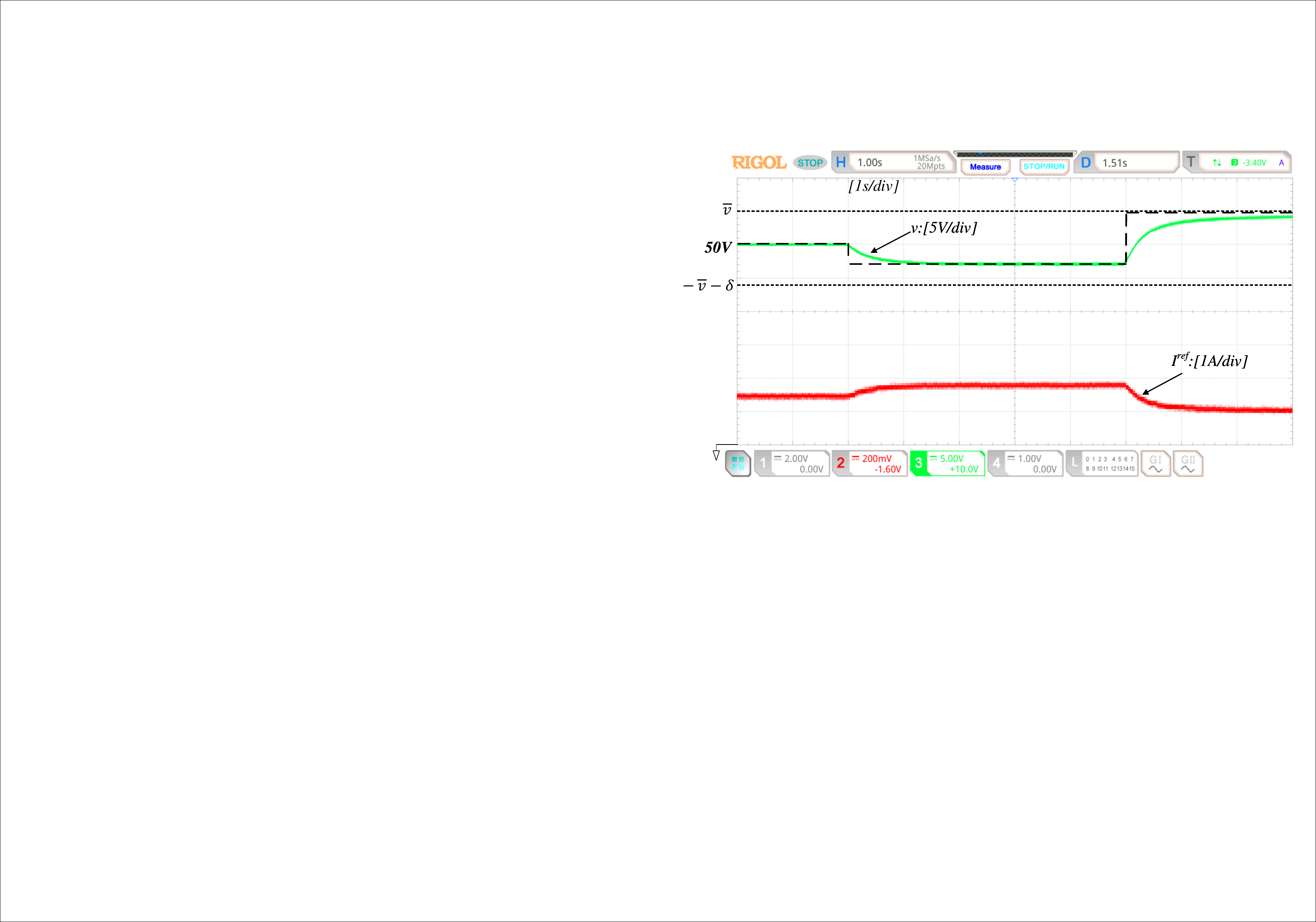}
    }
\\
    \subfloat[{ System response to reference changes under the implementation of the conventional saturated PI controller.} \label{subfig-2:exp_ref_PI}]{%
        \includegraphics[trim=30.5cm 19cm 0.5cm 6.5cm,clip,width=0.95\columnwidth]{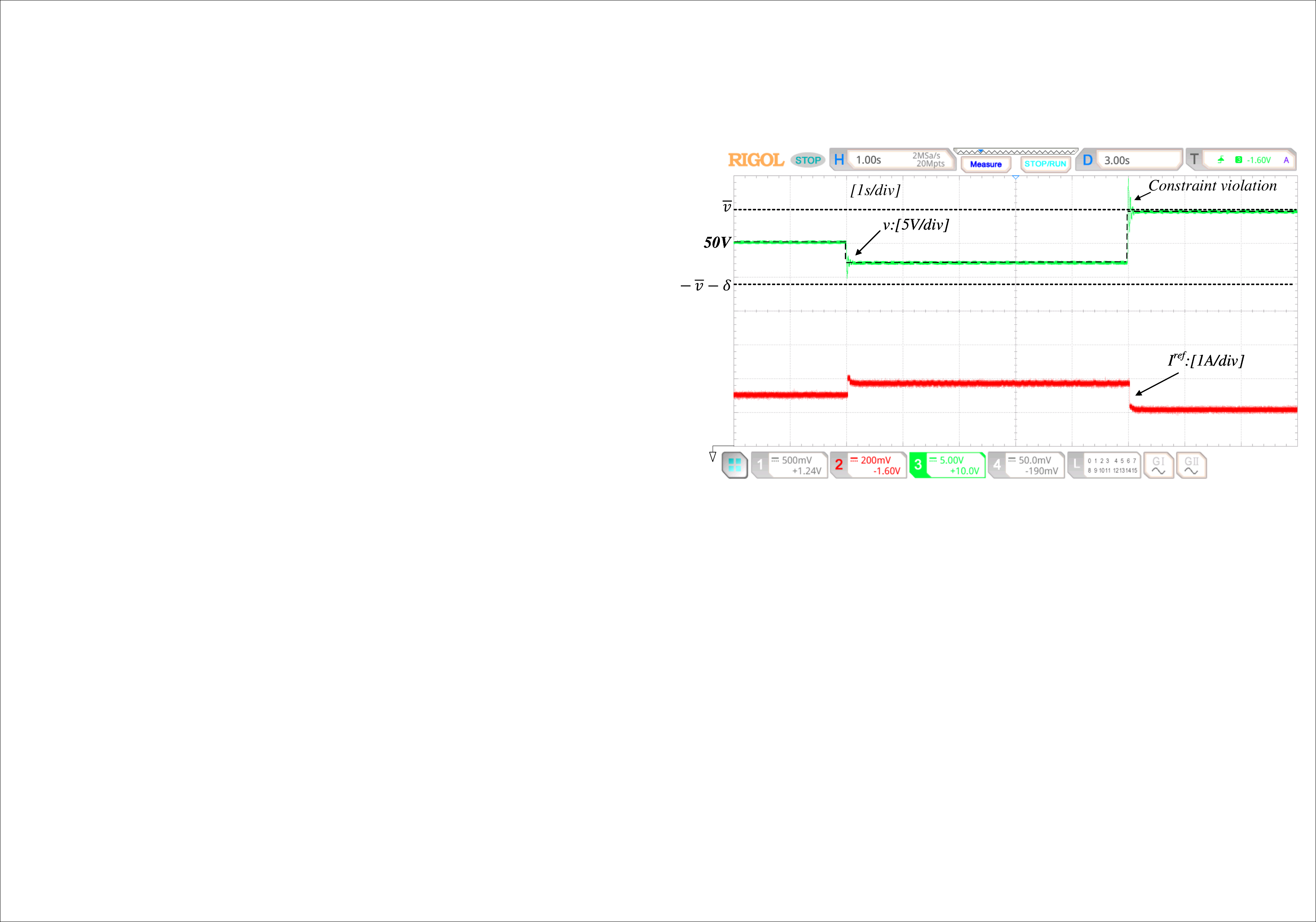}
    }
    \caption{{ Comparison of system response with respect to reference changes. Voltage is depicted with \textit{green} and current by \textit{red}. The upper/lower bounds are depicted by dotted lines. }}
    \label{fig:Experiment_Ref_Change}
\end{figure}
\subsection{Load demand change}

The first test scenario is formulated, where all three controllers are required to keep the output voltage equal to the rated at $v_i = v_i^o = 50 V$. At time $t = 0s$ the load demand is $P = 20 W$. Then, at time $t=0.4s$ the CPL demand changes to $P=150W$, where the controllers restore the voltage to the rated value after the voltage drop caused by the load change. The results are depicted in Fig.~\ref{subfig-1:exp_load_nBIC}, Fig.~\ref{subfig-2:exp_load_BIC} and Fig.~\ref{subfig-2:exp_load_PI} respectively. It can be seen that the proposed work offers a significant improvement in restoring the load voltage to the desired value, both in settling time and in transient performance. It is important to highlight that the positive invariance analysis of Section IV only requires boundedness of the maximum load demand, and it is not restricted to a specific load behaviour. Therefore, the behaviour observed in Fig.~\ref{subfig-1:exp_load_nBIC} is guaranteed, despite the fact that there exist many different load behaviours in practice.
\subsection{Voltage reference changes}
In order to demonstrate the boundedness property as well as compare the transient performance of the proposed approach, we continue the experiment with a sequential change of the reference voltage. We begin the experiment at time $t=0s$ with shifted voltage reference $r = 0 V$, \ie  we require output voltage equal to the rated. Then, at time $t = 2s$ the reference changes to $r = -3 V$ and then at time $t= 7 s$ the reference changes again to $r = 4.5 V$. The results are depicted in Fig.~\ref{fig:Experiment_Ref_Change}. Similarly to the previous case , a significant improvement in the settling time is observed, where the proposed approach is able to closely track the reference step changes. An important improvement is also evident when the reference takes values close to the boundary of the RPI set, \ie when the first parenthesis of the integrator dynamics approaches zero and thus increasing the convergence time of the proposed approach. Despite this, the proposed controller demonstrates lower convergence time compared to the bounded integral control introduced in \cite{konstantopoulos2020state}. { At the same time, while the proposed controller achieves similar convergence time with the conventional PI controller, but the latter fails to guarantee satisfaction of the operational constrain, as demonstrated in Fig. \ref{subfig-2:exp_ref_PI}.}
%
%
\begin{figure}[t]
	\centering
        \includegraphics[trim=3.5cm 4.5cm 4.5cm 4.5cm,clip,width=\columnwidth]{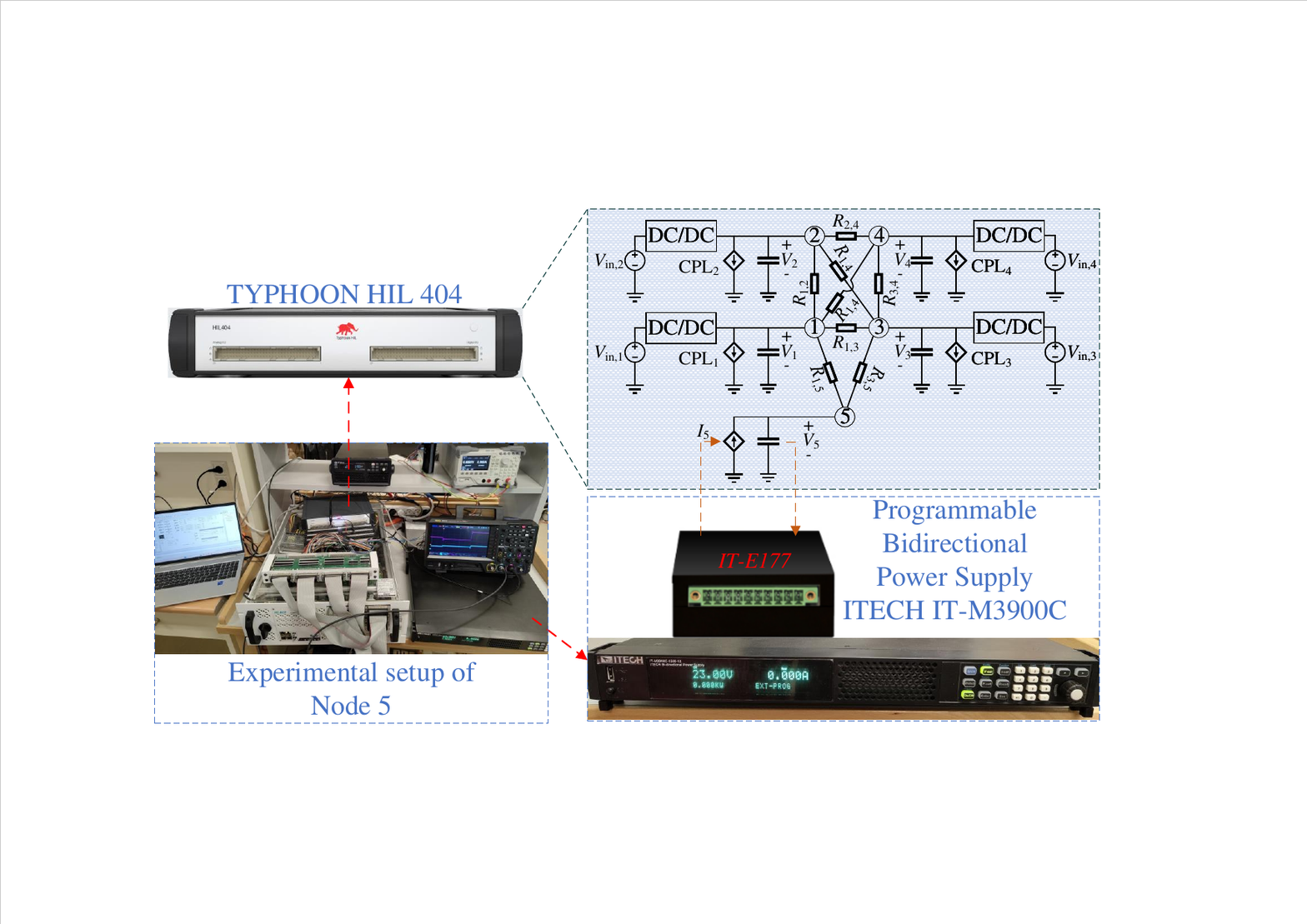}
        \caption{{ Experimental setup with PHIL the considered network topology, implemented via a \textit{Typhoon HIL 404}. The network consists of 5 nodes, each representing a local DC-DC buck converter connected to a local CPL and its neighbours via distribution lines.}}
        \label{fig:PHIL} 
\end{figure}
\begin{table}[t]
\centering
\begin{tabular}{c|c}
Parameter & Value \\
\hline
C [$\mu F$] & $\{ 2200, \ 2100,\ 2000,\ 2100, \ 2000 \}$\\
\hline
$R_{ij}[\Omega],\ (i,j) \in \mc{E}$ & $\{1.5,\ 0.5,\ 1,\ 0.4, \ 1, \ 1 \}$\\
\hline
$k_{I,i}$ & $1$ \\
\hline
$K_{i}$ & $20$ \\
\hline
$M_i$ & $100$ \\
\hline
$\varepsilon_i$ & $0.1$ \\
\hline
$\delta_i$ & $1$ \\
\hline
$m_i$ & $\{0.4, \ 0.4, \ 0.2, \ 0.2, \ 0.2 \}$ \\
\hline
\\
\end{tabular}
\caption{Network component and controller parameter values of real-time HIL scenario.}
\label{tab:Sims}
\end{table}
\begin{figure}[t]
	\centering
		\includegraphics[width=0.9\columnwidth]{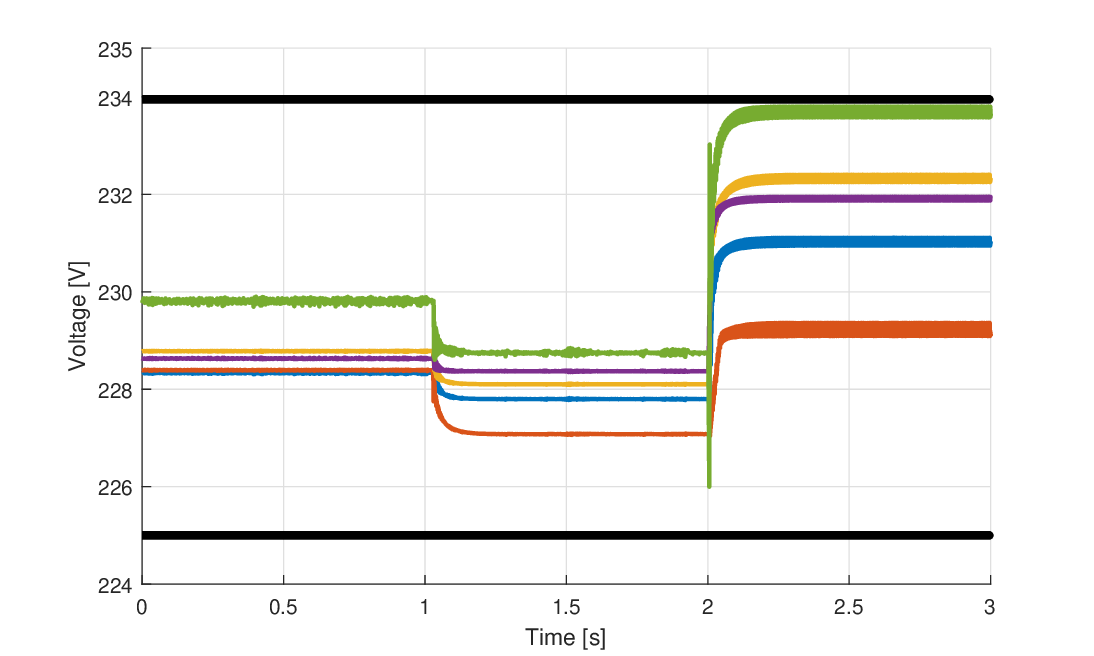}
        \caption{Voltage trajectories of Node 1 (\textit{blue}), Node 2 (\textit{red}), Node 3 (\textit{yellow}), Node 4 (\textit{purple}) and Node 5 (\textit{green}), under the proposed controller.} 
        \label{fig:voltage_sharing} 
\end{figure}
\begin{figure}[t]
	\centering
		\includegraphics[width=0.9\columnwidth]{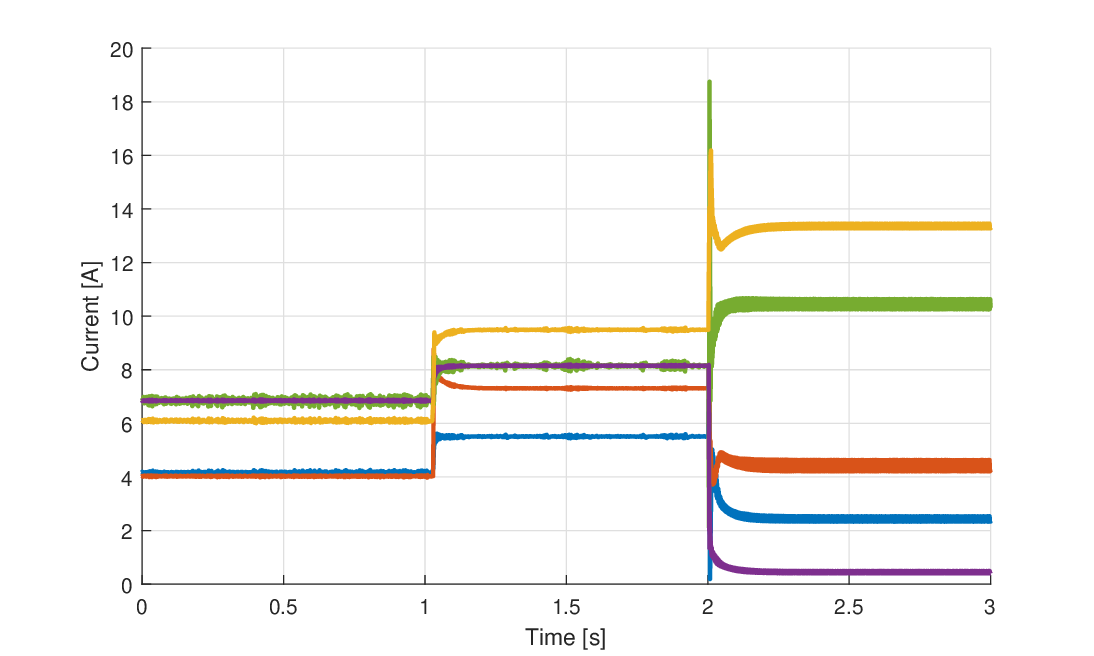}
        \caption{Current trajectories of Node 1 (\textit{blue}), Node 2 (\textit{red}), Node 3 (\textit{yellow}), Node 4 (\textit{purple}), and Node 5 (\textit{green}), under the proposed controller.} 
        \label{fig:current_sharing} 
\end{figure}
\begin{figure}[t]
	\centering
		\includegraphics[width=0.9\columnwidth]{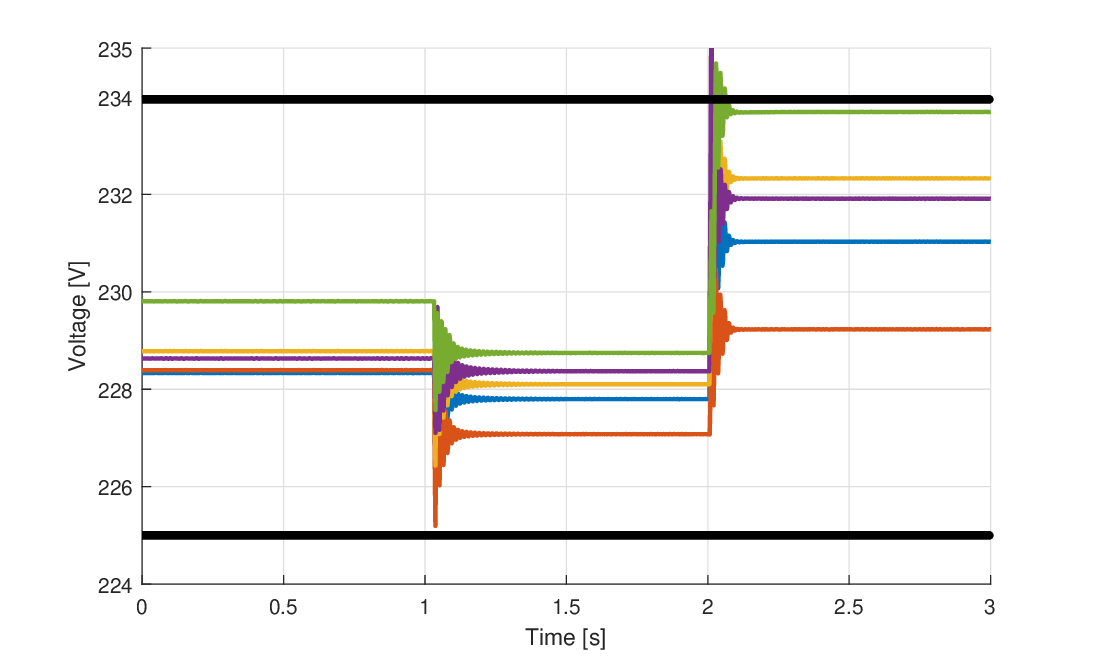}
        \caption{{Voltage trajectories of Node 1 (\textit{blue}), Node 2 (\textit{red}), Node 3 (\textit{yellow}), Node 4 (\textit{purple}), and Node 5 (\textit{green}), under the conventional saturated PI controller. Constraint violation occurs due to the load change at $t=2s$.} }
        \label{fig:voltage_sharing_PI} 
\end{figure}
\begin{figure}[t]
	\centering
		\includegraphics[width=0.9\columnwidth]{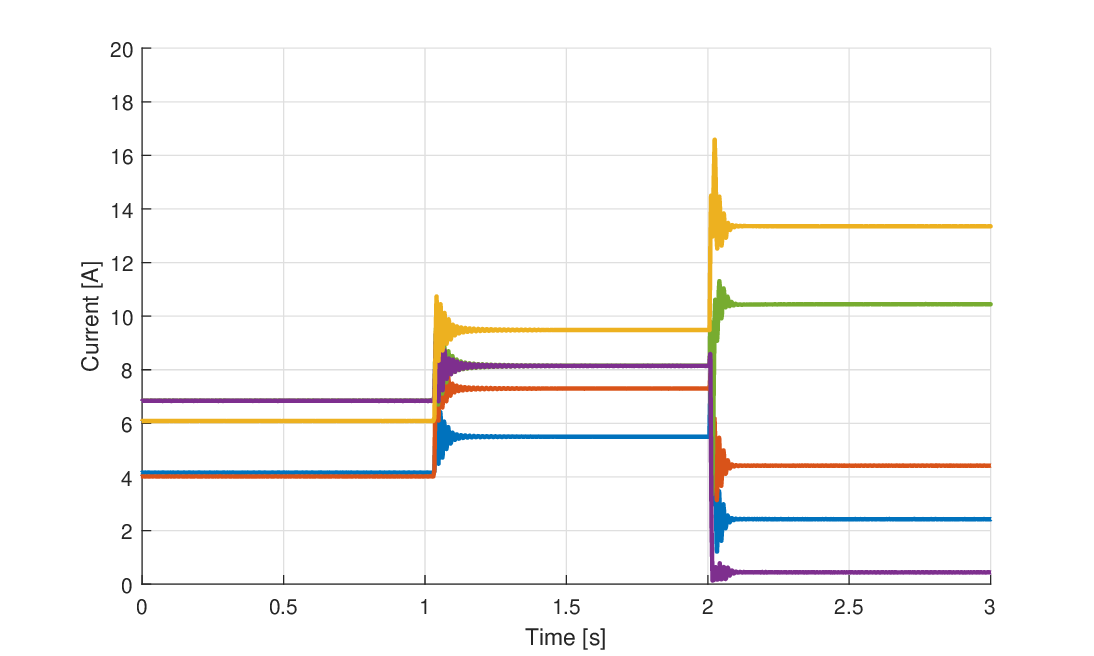}
        \caption{{ Current trajectories of Node 1 (\textit{blue}), Node 2 (\textit{red}), Node 3 (\textit{yellow}), Node 4 (\textit{purple}), and Node 5 (\textit{green}), under the conventional saturated PI controller.} }
        \label{fig:current_sharing_PI} 
\end{figure}
%
%
\begin{figure}[t]
	\centering
 		\includegraphics[trim=30.5cm 19cm 0.5cm 6.5cm,clip,width=0.9\columnwidth]{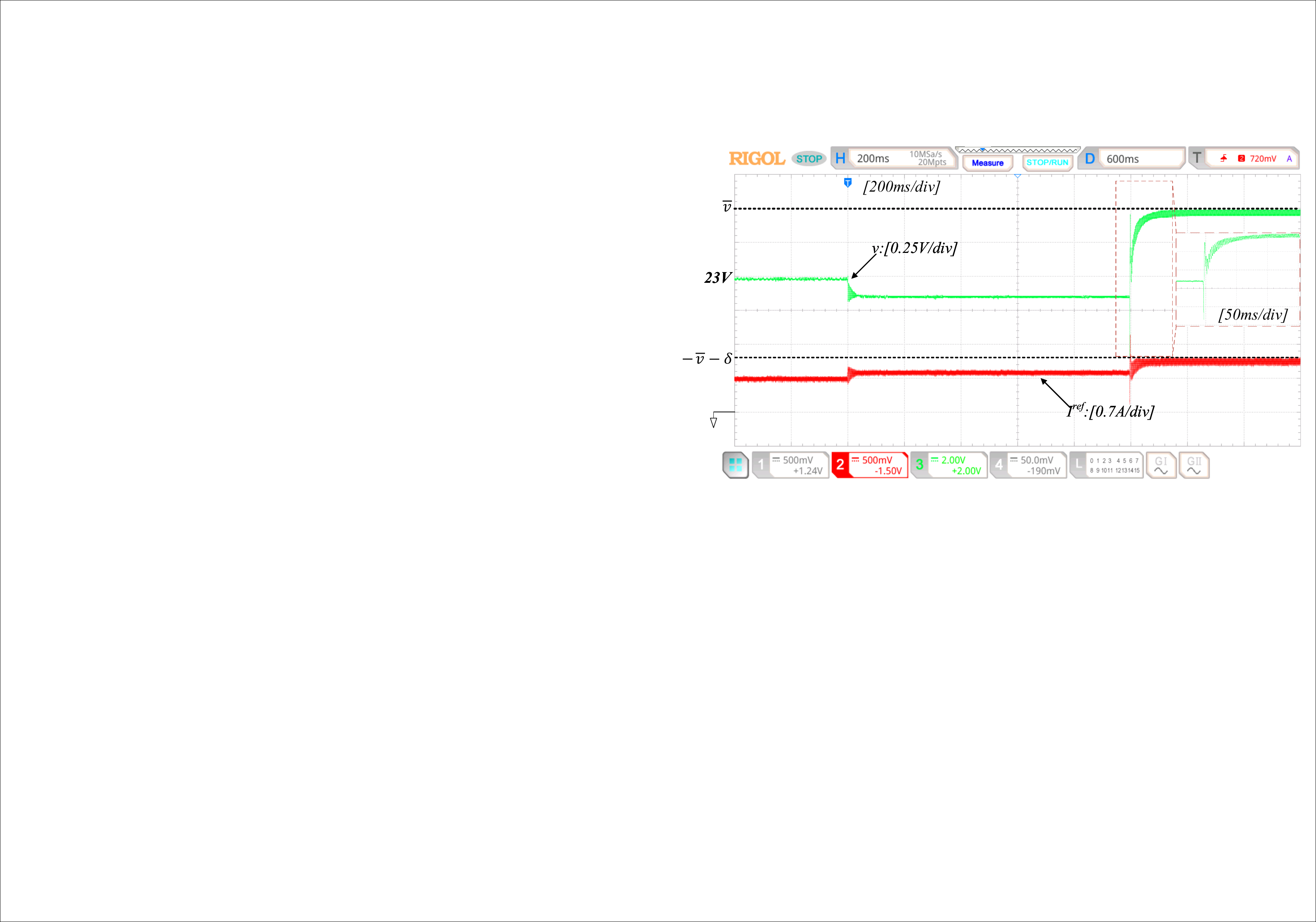}
        \caption{{Experimental response of Node 5 to reference change under the implementation of the proposed controller}}
		\label{subfig-1:exp_PHIL_nBIC} 
\end{figure}
\begin{figure}[t]
	\centering
        \includegraphics[trim=30.5cm 19cm 0.5cm 6.5cm,clip,width=0.9\columnwidth]{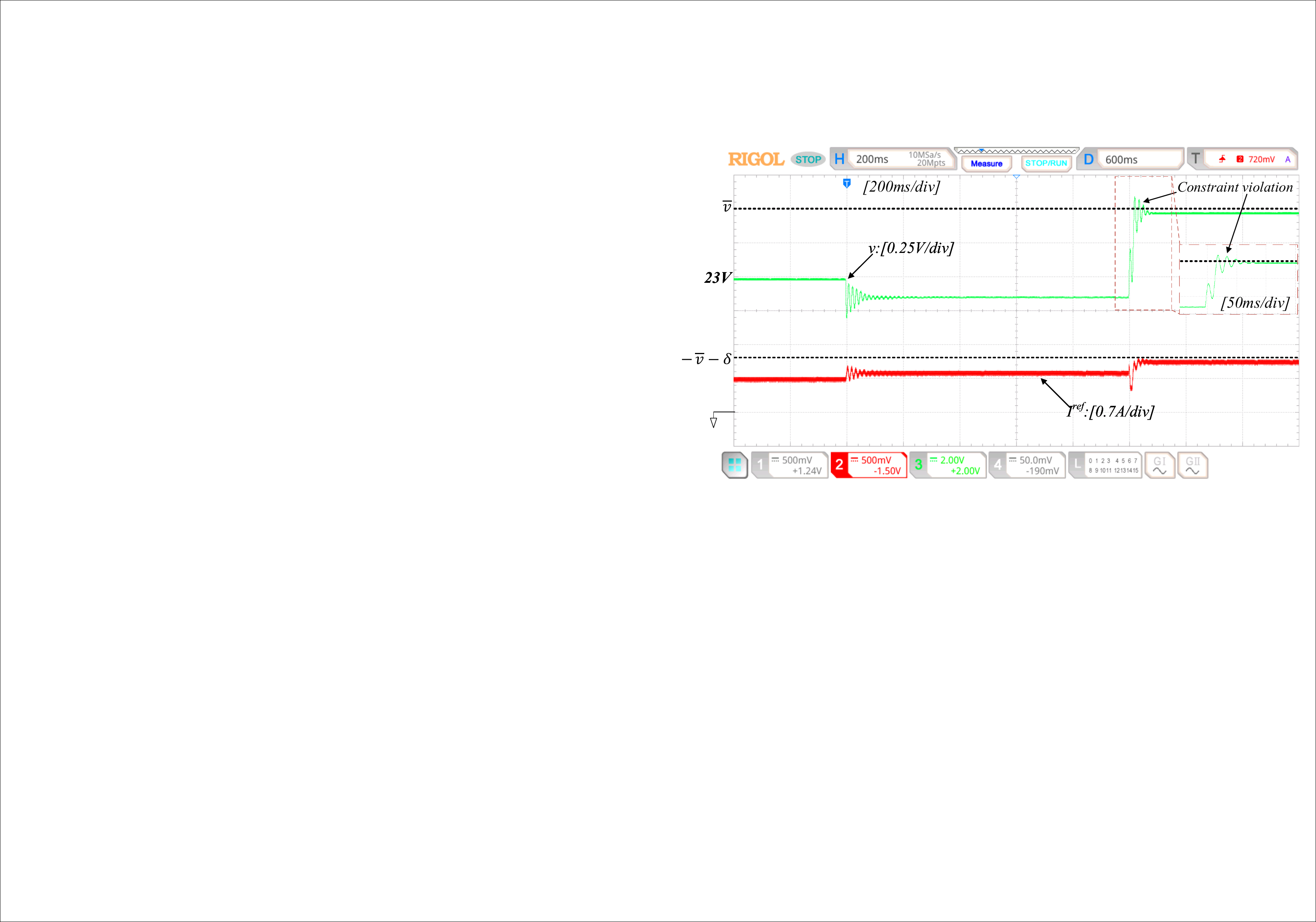}
        \caption{{Experimental response of Node 5 to a reference change under the implementation of the conventional saturated PI controller.}}
		\label{subfig-2:exp_PHIL_PI} 
\end{figure}
\section{Experimental PHIL Results}
In this section, we will verify the theoretic results of presented in the previous sections via real-time PHIL results obtained using a \textit{Typhoon HIL 404} device and the experimental setup of the previous section. The entire PHIL implementation is depicted in Fig.~\ref{fig:PHIL}, where a meshed DC Microgrid is considered consisting of five nodes. The 5th node is experimentally validated using a real setup (power converter, CPL, controller) and is integrated with the rest of the Microgrid via the Typhoon HIL 404 device and the programmable bidirectional power supply, that captures the dynamic interaction with the network. { Specifically, the capacitor voltage of Node 5 is computed from the HIL-based Microgrid and fed to a bidirectional power supply. Then, the controller of Node 5 is implemented on the experimental setup and the output current is measured and fed back to the Typhoon HIL unit, thus closing the power and control loop of the entire PHIL system, as depicted in Fig.~\ref{fig:PHIL}. Considering the safety of the equipment, scaled-down values of the current and voltage magnitudes are fed to the experiment, applying a 1:10 ratio between the HIL and the experimental process.} The chosen network and control parameters are summarized in Table~\ref{tab:Sims}. The shifted nodal constraint is set to $225 V \leq \tilde{v}_i \leq 234 V$, the rated voltage is chosen as $v^o = 230 V$ and the load demand attains a maximum value at $P_{\ts{max},i} = 2 kW$. 

In order to achieve proportional power sharing of the loads, a droop controller is adopted, where the nodal reference voltage is computed by $v_i^{\ts{ref}} = v_i^o - m_i I_{o,i} + \Delta v_i$, with $m_i \in \mbb{R}_{>0}$ the droop coefficient. The parameter $\Delta v_i \in \mbb{R}$ represents a voltage shifting term that may be computed by a supervisory control level in order to correct the offset caused by the droop controller. This implies that in this case study, the shifted nodal voltage reference is given by the relation
\begin{equation}
r_i = - m_i I_{o,i} + \Delta v_i.
\end{equation}
The testing scenario is initialized at time $t=0s$ with $\Delta v_i = 0$ for all nodes, such that only the traditional droop controller is applied. The initial load demand vector is $P = \left\{1.5, \ 1, \ 1.3, \ 1.6 \right\} \ts{ kW}$, and one can notice the effect of the droop controller, \ie the network voltages are below the rated voltage $v^o$, see Fig.~\ref{fig:voltage_sharing}. Then, at time $t=1s$, the load demand changes to $P = \left\{1.5, \ 2, \ 2, \ 1.6 \right\} \ts{ kW}$, causing a drop on the network voltages, where the closed loop system remains within the desired voltage bounds. Then, at time $t=2s$ we assume that a supervisory control level is activated and produces a voltage shifting term $\Delta v_i = \{ 2, \ 1, \ 5, \ 10 \}$. At the same time, the load demand of Node 4 drops to $200$ W, {causing a faulty/abnormal operation with an unexpected increase to the respective nodal voltage.} As it was demonstrated by the theoretic results, the proposed control scheme successfully { demonstrates robustness to the fault} and enforces the upper bound on the voltage. 

{The network voltage and current states are depicted in Fig.~\ref{fig:voltage_sharing} and Fig.~\ref{fig:current_sharing} respectively. In addition, both state trajectories from the experimental realisation of Node 5 are shown in Fig.~\ref{subfig-1:exp_PHIL_nBIC}. As explained above, the voltage signal of Node 5 in Fig.~\ref{subfig-1:exp_PHIL_nBIC} is a 1:10 scaled version of the respective nodal voltage depicted in Fig.~\ref{fig:voltage_sharing} (green trajectory), which is the reason we observe an identical transient behaviour. Using the adopted methodology, the bidirectional power supply realises the dynamic effects of the Microgrid, representing a real-environment scenario.} Furthermore, in order to demonstrate the effectiveness of the proposed controller, the entire experiment is repeated with the PI controller from the previous section. {The respective network state trajectories are shown Fig.~\ref{fig:voltage_sharing_PI} and Fig.~\ref{fig:current_sharing_PI}. Similarly to the previous case, the scaled voltage and current values of Node 5 are depicted in Fig.~\ref{subfig-2:exp_PHIL_PI}, showing again identical transient behaviour between the Typhoon HIL and the experiment. The results illustrate that the conventional PI controller violates the operational constraint of the upper voltage bound at the time of the faulty/abnormal operation.}
\begin{remark}
While there exist many different tuning combinations for the conventional saturated PI controller, it is not possible to guarantee \textit{a-priori} that the closed-loop system can satisfy the desired constraints, or even attain stable equilibria, without knowledge of the network parameters. Contrary to this, application of the proposed controller immediately ensures that the state boundedness property holds at all times, independently of the specifications of each individual case study.
\end{remark}
The above test scenario illustrates the fast convergence characteristics of the proposed approach, while also verifies the theoretic properties of the controller, \ie imposing a uniform bound on the local voltage, while at the same time counteracting the destabilizing effect of the CPLs in the network.
\section{Conclusions}
This paper proposes a decentralized, nonlinear controller for DC microgrids with CPLs. It is rigorously proven that the proposed approach ensures the existence of a robustly positive invariant set under the solution of the dynamics. Analytic condition are provided on the choice of the controller parameters such that the desired behaviour is achieved, even during fluctuations of the load demand. Furthermore, the use of a nonsmooth function is shown to greatly improve the convergence properties of the closed loop system, while analytic stability guarantees were also provided utilizing Lyapunov theory. { The proposed control law utilizes only locally available information at each node, without requiring a communication infrastructure nor knowledge of the network parameters. This allows for a completely decentralized operation, extending the range of possible applications and allowing flexible integration with supervisory control architectures. }Both the experimental and real-time PHIL results showed that the proposed control scheme displays significantly improved behaviour over previous approaches, while at the same time is able to ensure over/under-voltage protection of the equipment during unmodelled load fluctuations. Future studies will aim to study the incorporation of supervisory control schemes and study the interaction with the primary controller dynamics.
\bibliography{\myreferences}

\begin{IEEEbiography}[{\includegraphics[width=1in,height=1.25in,clip,keepaspectratio]{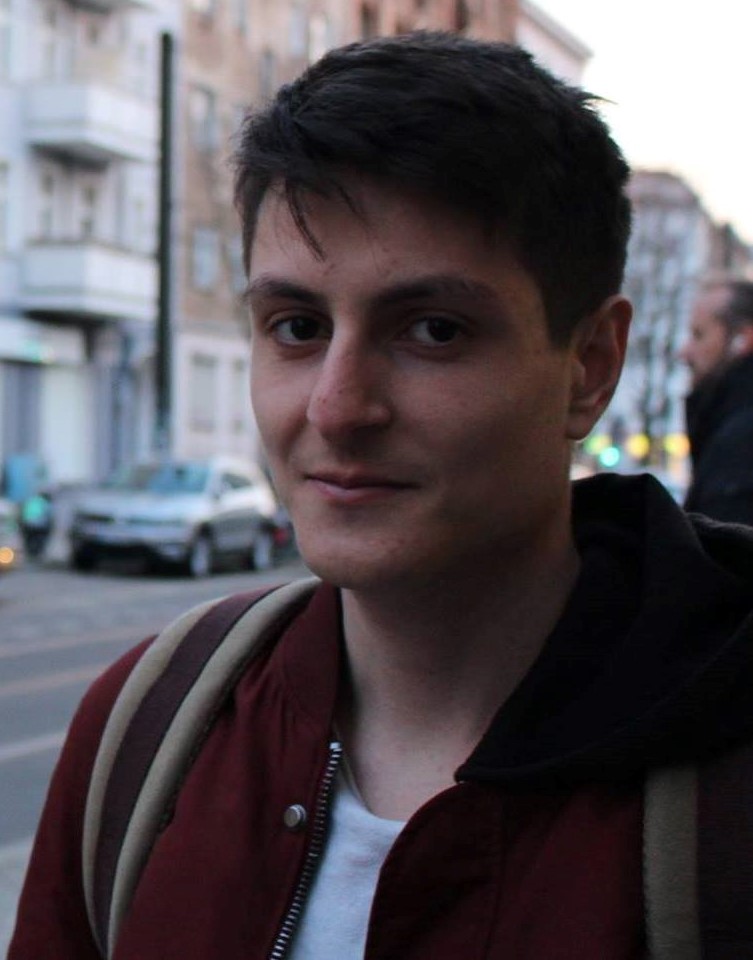}}]{Grigoris Michos} received his bachelor’s degree in Automation Engineering from the West Attica University, Greece in 2017, an MSc degree in Advanced Control and Systems Engineering from the Department of Automatic Control and Systems Engineering, University of Sheffield, UK in 2019 and the Ph.D in 2023 from the same university. Since 2024 he is a Postdoctoral Researcher with the Department of Electrical and Computer Engineering, University of Patras. His research interests include nonlinear system analysis and control, robust and distributed optimization-based methods and power network applications.
\end{IEEEbiography}

\vskip 0pt plus -1fil

\begin{IEEEbiography}[{\includegraphics[width=1in,height=1.25in,clip,keepaspectratio]{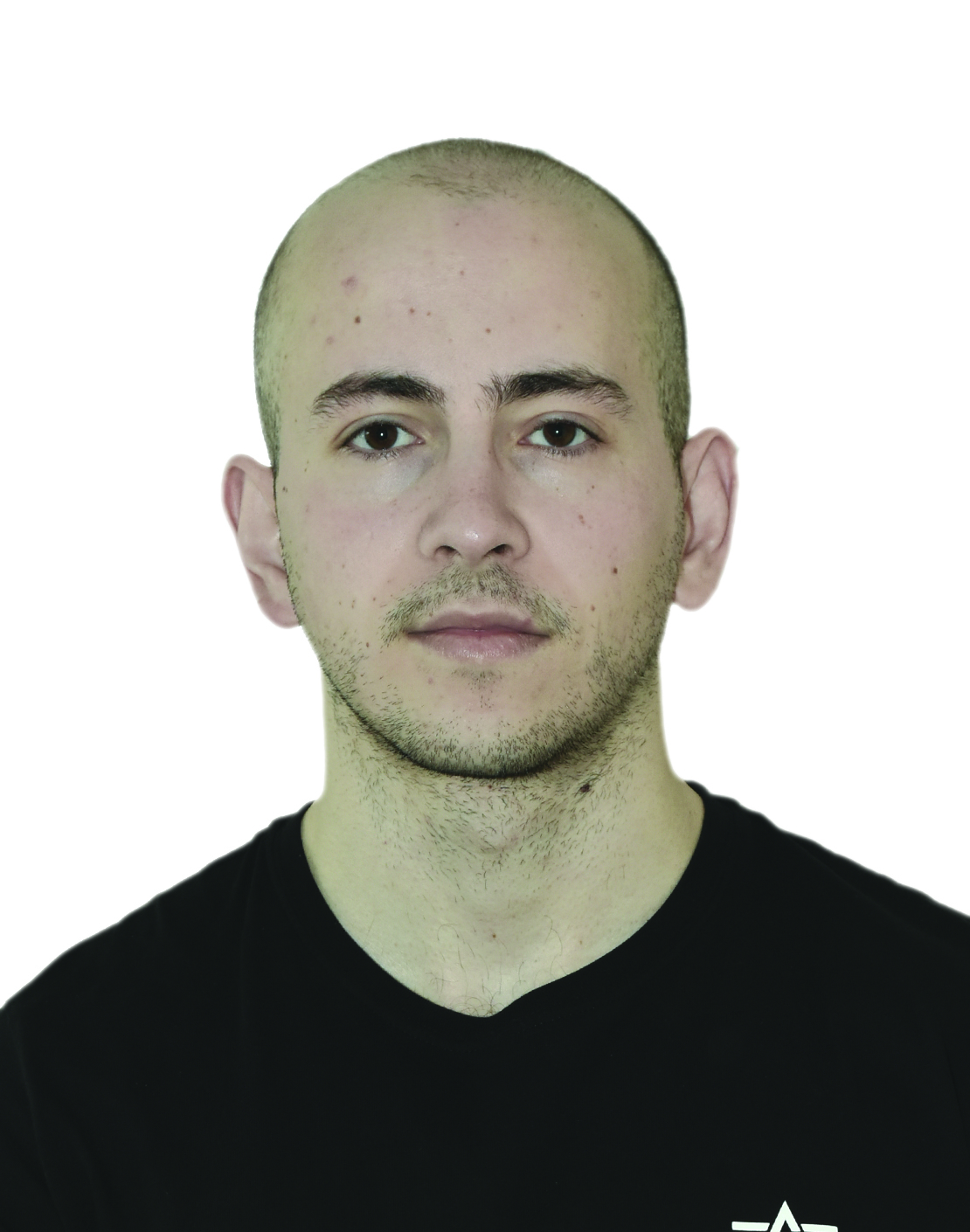}}]{Apostolos S. Manasis} received the M.Eng. degree in electrical and computer engineering in 2023, from the Department of Electrical and Computer Engineering, University of Patras, Patras, Greece. He is currently working toward the Ph.D. degree in electrical engineering. His research interests include control, modelling and stability analysis of non-linear systems applied on electromotive systems.
\end{IEEEbiography}

\vskip 0pt plus -1fil

\begin{IEEEbiography}[{\includegraphics[width=1in,height=1.25in,clip,keepaspectratio]{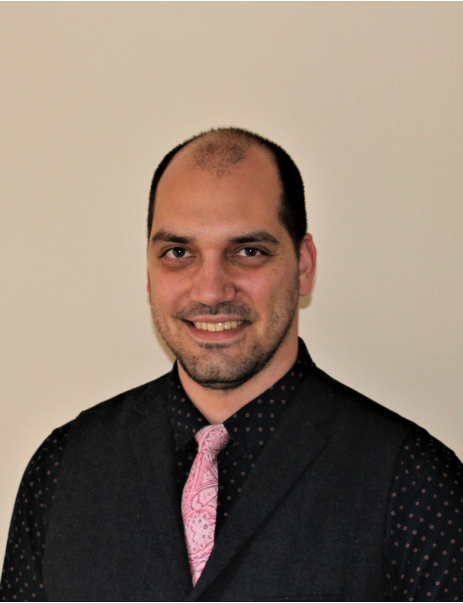}}]{George C. Konstantopoulos} (Member, IEEE) received the Dipl.Eng. and Ph.D. degrees in electrical and computer engineering from the Department of Electrical and Computer Engineering, University of Patras, Patras, Greece, in 2008 and 2012, respectively. From 2011 to 2012, he was an Electrical Engineer with the Public Power Corporation of Greece. In 2013, he joined the Department of Automatic Control and Systems Engineering, The University of Sheffield, Sheffield, U.K., where he held the positions of Research Associate, Research Fellow, Lecturer and Senior Lecturer. Since 2019, he has been with the Department of Electrical and Computer Engineering, University of Patras, where he is currently a Professor. His research interests include nonlinear modeling, control and stability analysis of power converters in microgrid and smart grid applications, renewable energy systems and electrical drives. He has been an EPSRC UKRI Innovation Fellow in the priority area of cheap and clean energy technologies and is an Associate Editor for IET Smart Grid Journal and International Journal of Systems Science. He is a Member of the National Technical Chamber of Greece. 
\end{IEEEbiography}

\end{document}